\documentclass[letterpaper]{article}
\usepackage[preprint]{aaai2027}
\copyrighttext{Accepted at the 6th Annual AAAI Workshop on AI to Accelerate Science and Engineering (AI2ASE), AAAI 2027.}
\usepackage[hyphens]{url}
\usepackage{graphicx}
\usepackage{natbib}
\usepackage{caption}
\usepackage{booktabs}
\usepackage{amsmath}
\usepackage{pdfpages}
\pdftrailerid{}
\newcommand{\BA}{\mathrm{BA}}

\title{Recovering Transcriptomic Classification Accuracy\\from Unlabelled Prediction Scores}
\author{
    Denali Archer\textsuperscript{\rm 1},
    Frederik Kelbel\textsuperscript{\rm 2}
}
\affiliations{
    \textsuperscript{\rm 1}Department of Genetics, University of Cambridge\\
    \textsuperscript{\rm 2}Department of Computing, Imperial College London\\
    daa46@cam.ac.uk, f.kelbel@ic.ac.uk
}
\begin{document}
\maketitle

\begin{abstract}
Transcriptomic classifiers can lose accuracy across studies even when disease discrimination remains strong, because shifts in prediction scores can render their original thresholds unreliable. We quantify how much of this lost accuracy can be recovered from unlabelled prediction scores in a new cohort, without retraining, target disease labels or the original training data. We developed MIX, a safeguarded unequal-variance Gaussian-mixture recalibration procedure, and evaluated it against pre-specified recovery and harm criteria. Across three sequential, protocol-frozen retrospective evaluations covering 43 cohorts and 2,158 participants, MIX met its success criterion on new cohorts, with separately trained classifiers for two additional diseases, and in colon-to-ileum transfer. Mean balanced accuracy increased from 0.68 to 0.88 across 22 atopic-dermatitis and ulcerative-colitis cohorts (1,404 participants), from 0.83 to 0.92 across psoriasis and Crohn's disease cohorts, and from 0.57 to 0.72 when a colon-trained classifier was applied to ileal tissue. Using only prediction scores, MIX achieved mean accuracy comparable to reference expression-level batch correction. In a separate held-out evaluation, equal-variance recalibration (BG14) fitted on scores from 16 unlabelled participants increased mean balanced accuracy from 0.72 to 0.90. Supervised updating first reached comparable mean performance with eight labelled participants. Additional analyses using the nonlinear model TabPFN improved mean accuracy across all three evaluations, although cross-tissue recovery fell below the required 50\% median. These results show that poor cross-study accuracy need not reflect a loss of disease discrimination. Substantial accuracy losses can be recovered through score-only threshold recalibration. This work offers an information-efficient approach to classifier reuse while identifying limitations that threshold adjustment cannot overcome.
\end{abstract}

\section{Introduction}
\begin{figure*}[t]
\centering\includegraphics[width=\textwidth]{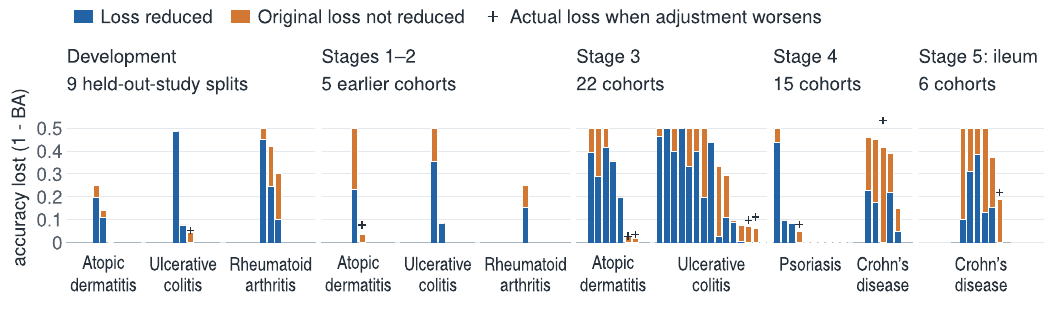}
\caption{Label-informed decomposition of balanced accuracy (BA) lost at the original threshold, $1-\BA$, by development split or cohort, grouped by disease and ordered by original loss. Blue shows loss reduced by leave-one-out threshold adjustment: each participant's threshold maximises BA on the other labelled participants. Orange is original loss not reduced; for worsening outcomes, blue is zero and $+$ marks higher adjusted loss. Remaining error includes score overlap and threshold-estimation variability. Labels inform this diagnostic only, not score-only repair. Cohort values are in the supplement.}
\label{fig:decomposition}
\end{figure*}

Transcriptomic classifiers may retain strong disease discrimination in independent studies yet lose classification accuracy when their prediction-score distributions shift. Differences in laboratory protocols, measurement platforms and cohort composition can contribute to these shifts. We address their effect on classification by re-estimating the classification threshold from unlabelled target-cohort scores, without modifying the underlying gene-expression measurements.

Figure~\ref{fig:decomposition} covers nine leave-one-study-out development splits, five earlier external cohorts (Stages~1--2) and the subsequent evaluations of new cohorts (Stage~3), new diseases (Stage~4) and colon-to-ileum transfer (Stage~5).

Previous research has shown that classifiers performing well within their original studies may fail to achieve comparable accuracy when evaluated on independent cohorts \citep{bernau2014crossstudy,zhang2020impact}. Research in sepsis transcriptomics showed that classifiers can retain strong disease discrimination even when shifts in prediction scores render their original classification thresholds unreliable \citep{zheng2026highauroc}. We test whether unlabelled prediction scores can restore accuracy without target labels or original training expression data, across 43 cohorts, four inflammatory diseases and three tissues, with an additional nonlinear analysis. The primary evaluations were fixed before target labels were read and assess both gains and potential harm.

Even without disease labels, a new classification threshold can be estimated by fitting two Gaussian distributions to the prediction scores, representing the likely disease and control groups. The equal-variance method developed by \citet{brummer2014generative}, referred to here as BG14, places the threshold midway between the means of two fitted distributions. The unequal-variance approach (MIX) allows the distributions to differ in spread and estimates a threshold where their densities intersect, while retaining the original threshold when one fitted group is very small or the two score distributions overlap strongly.

Both approaches require only the prediction scores generated by an existing classifier, alongside its usual preprocessing, without needing disease labels or access to the original training data. This distinguishes score-only recalibration from methods such as unsupervised prediction alignment (UPA), which requires reference scores from the original study and its classification threshold; reference ComBat, which requires gene-expression data from both the target and original training studies; and supervised updating, which relies on labelled target samples.

In practice, a previously trained classifier is applied to a new cohort using its established preprocessing and gives one prediction score per participant. A Gaussian-mixture model is then fitted to these unlabelled scores to estimate an updated classification threshold, without retraining the classifier. While labelled data are required to develop the original classifier, disease status in the new cohort is not needed for recalibration and is examined only during retrospective evaluation, after the predictions and classification threshold have been frozen.

We developed MIX as a score-only recalibration procedure combining unequal-variance Gaussian-mixture fitting with safeguards against unreliable threshold adjustment. Its design was motivated by the possibility that disease and control score distributions differ in both location and dispersion across biological studies. Our principal contribution is the pre-specified biological evaluation of this approach under restricted information requirements. Comparison with the established equal-variance BG14 method further allows us to examine the practical consequences of alternative mixture assumptions and reference-batch sizes. Following nine development splits, each holding out one study, and five earlier external cohorts, we conducted three retrospective evaluations in which protocols, predictions and success criteria were fixed before target disease labels were examined.

Together, these evaluations covered 43 cohorts and 2,158 participants, extending from independent cohorts of the original diseases to additional inflammatory diseases and cross-tissue transfer. Mean balanced accuracy increased from 0.68 to 0.88, 0.83 to 0.92 and 0.57 to 0.72 across the three stages, respectively. Additional analyses examined the generalisability of these findings using a nonlinear classifier, compared score-only recalibration with methods requiring additional information, and evaluated its effectiveness using only 16 unlabelled reference scores per study. We also examined when recalibration provides limited benefit or introduces classification errors.

\begin{figure*}[t]
\centering\includegraphics[width=\textwidth]{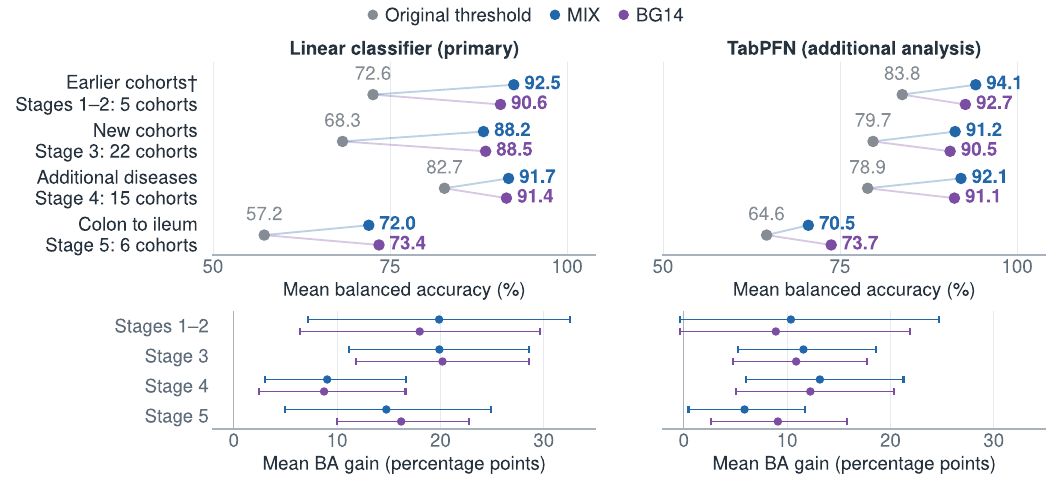}
\caption{Recovery of whole-cohort classification accuracy for the linear classifier (left) and TabPFN v2 \citep{hollmann2025accurate} (right). Top: equal-cohort mean BA; bottom: paired mean gains with post-hoc 95\% cohort-bootstrap intervals. All cohorts, including worsening outcomes, are retained; fitting is transductive. For the linear classifier in Stages~3--5, MIX was pre-specified and BG14 was post hoc except in Stage~5; $^{\dagger}$additional analyses. With TabPFN, neither MIX nor BG14 lowered any cohort's BA by more than 0.05. Linear Stage~5 (six cohorts): exact unadjusted sign-flip $p=0.125$ (MIX), $0.03125$ (BG14). Exact values: supplement; harms: Table~\ref{tab:methods}.}
\label{fig:biological_recovery}
\end{figure*}
\section{Related Work}

Cross-study prediction and replicability remain important challenges for transcriptomic classifiers \citep{bernau2014crossstudy,zhang2020impact,patil2018training,zhang2021robustifying}. Established approaches, including ComBat, reference-batch ComBat, add-on normalisation and frozen surrogate variable analysis, address shifts in expression measurements but require access to gene-expression data \citep{johnson2007combat,zhang2018alternative,hornung2017improving,parker2014removing}. Their effectiveness can also be influenced by batch composition \citep{patil2015test,zhao2015molecular}. Within-sample ranks support single-sample classification \citep{geman2004classifying,tan2005simple,afsari2014rank}. These approaches differ from adjusting the decisions of an existing classifier using its prediction scores alone.

\citet{zheng2026highauroc} showed that external sepsis classifiers can retain high discriminatory performance despite unreliable decision thresholds, using one development and three external blood cohorts to examine rank normalisation and robust scaling of expression. In their benchmark, sigmoid and isotonic calibration fitted using training-cohort data did not restore fixed-threshold performance in external cohorts affected by training-derived standard or robust scaling. Our study addresses a different information setting by evaluating score-only recalibration across 43 cohorts, four inflammatory diseases and three tissues, using prediction scores alone.

Unsupervised Gaussian-mixture score calibration is established: \citet{brummer2014generative} derived an equal-variance maximum-likelihood rule and a Bayesian analysis. We evaluate the former (BG14) alongside an unequal-variance implementation (MIX) with safeguards against unreliable fitting. \citet{colmant2024amyloid} used an unequal-variance mixture to threshold a plasma amyloid biomarker, not transferred classifier scores. Unsupervised prediction alignment (UPA) aligns target scores to the model's scores on the original study under approximately preserved case fractions in medical imaging \citep{roschewitz2023automatic}, whereas our score-only methods require no such reference. Label-shift approaches instead assume invariant class-conditional distributions \citep{saerens2002adjusting,lipton2018detecting,alexandari2020maximum}. Supervised intercept and slope updating, with shrinkage and control of update complexity, requires labelled target examples \citep{steyerberg2004validation,vergouwe2017closed,vancalster2016calibration}. We compare score-only recalibration with expression-level correction and supervised updating under explicit information requirements, including matched unlabelled-score and labelled-sample budgets. Our evaluation assesses recovery, harm and held-out performance with 16 unlabelled reference scores per study.

\section{Data and Study Design}

Following nine leave-one-study-out development splits and five earlier external cohorts evaluated in Stages~1--2, three primary retrospective evaluations tested new cohorts of the original diseases (Stage~3), additional diseases with newly trained classifiers but unchanged recalibration settings (Stage~4), and transfer of the unchanged colon-trained Crohn's disease classifier to ileum tissue (Stage~5; Fig.~\ref{fig:biological_recovery}). For Stages~3--5, protocols and predictions were fixed before target disease labels were examined. Each later stage was designed after the preceding results were known. The additional TabPFN analyses used the same cohorts and came later.

Classifier development covered rheumatoid arthritis versus non-inflammatory synovial controls (RA), atopic dermatitis lesions versus healthy skin (AD), and active ulcerative colitis versus control colonic mucosa (UC). Nine studies from the Gene Expression Omnibus (GEO), maintained by the US National Center for Biotechnology Information \citep{barrett2013geo}, provided 506 development samples, with three studies per disease. Nine leave-one-study-out splits were used to select the recalibration procedure. Two earlier external stages evaluated five additional cohorts comprising 158 participants. Stage~1 was specified before its results were known; Stage~2 was designed after Stage~1. Dataset accessions, platforms, group sizes, gene coverage and source publications are documented in the supplement.

The main classifier is a class-balanced logistic regression with an $\ell_2$ penalty, pooled across the development studies and trained on standardised expression of a fixed gene list for each task. Microarray values follow a fixed $\log_2(x+1)$ scaling rule and probes are averaged per gene; RNA sequencing (RNA-seq) counts become $\log_2(\mathrm{CPM}+1)$, with CPM the counts per million, and RNA-seq datasets deposited without counts follow a flagged alternative rule. A participant with repeated biopsies receives the average of their logit scores. A version built on the first 10 principal components of the expression data is a sensitivity analysis. Applying the trained model requires the same preprocessing.

For Stage~3, fixed GEO searches identified 703 records. Eligibility required at least five participants per class, reliable assignment of samples to participants, compatible single-channel measurements and no shared samples with earlier datasets. Studies from previously used centres were excluded unless the participants were clearly distinct; two accepted cohorts with links to development studies were flagged. Of 24 cohorts prepared without target labels, two failed the minimum 80\% classifier-gene coverage requirement. The remaining 22 cohorts included seven AD and fifteen UC cohorts (1,404 participants), spanning twelve platforms, thirteen microarray datasets and nine RNA-seq datasets. No eligible RA cohort was identified.

Stage~4 added psoriasis (PSO) and Crohn's disease (CD), selected on the basis of dataset availability after Stage~3 but before examining their target outcomes. For each disease, the three largest eligible studies were used to train a new classifier (289 PSO and 210 CD participants), while MIX and its settings remained unchanged. One psoriasis development study (GSE13355) was available only after batch correction. Fifteen eligible evaluation cohorts (ten PSO and five CD; 318 participants) were prepared without labels; eight datasets from previously used laboratories were excluded.

Stage~5 applied the unchanged Stage-4 Crohn's disease classifier, trained on colon tissue, to six eligible ileum cohorts (436 participants). Eligibility and preparation followed the existing Stage-4 rules, and both protocol and predictions were fixed before the ileum labels were examined.

For each frozen evaluation, protocols and code were hashed before prediction, and prediction outputs were hashed before target labels were accessed; each cohort was scored once. The code first reproduced the earlier external results exactly (supplement). The primary pre-specified evidence comprises the linear Stage-3, Stage-4 and Stage-5 evaluations, with BG14 also included in the Stage-5 protocol. Results from Stages~1--2, the TabPFN analyses, BG14 in earlier stages, and the held-out and label-budget experiments are additional analyses, marked $^{\dagger}$ in tables and figures.

\section{Methods}

\subsection{Decision repair and assumptions}

Let $z$ be a participant's classifier logit. The original rule, with its fixed threshold, predicts a case when $z\geq0$. Balanced accuracy is $\BA=\tfrac12(\text{sensitivity}+\text{specificity})$, the average of the fractions of cases and of controls classified correctly. For target class-conditional score densities $p_1,p_0$ and predicted-case region $A$,
\[
\BA=\tfrac12+\tfrac12\int_A(p_1(z)-p_0(z))\,dz.
\]
The unrestricted BA-optimal region is $\{p_1>p_0\}$, independent of target case fraction when class-conditional distributions stay fixed. A location shift preserves AUROC but moves a useful threshold. Under pure label shift the BA-optimal region is unchanged, so prior adjustment for population-probability calibration addresses a different objective.

MIX fits two unequal-variance Gaussian components to unlabelled target logits (10 initialisations of the expectation-maximisation algorithm). Cases are assumed to occupy the higher-mean component. With fitted means $\mu_k$, standard deviations $\sigma_k$, cohort size $n$ and $s=\sqrt{(\sigma_0^2+\sigma_1^2)/2}$, MIX retains threshold zero if the smaller mixture weight is below $\max(3/n,0.05)$ or separation $|\mu_1-\mu_0|/s<1$. Otherwise it uses an equal-density crossing between the means, or their midpoint if none exists. This variant was selected on the development splits and then kept unchanged.

Repair from unlabelled scores assumes that the scores contain two class-related groups. Unequal variances can produce two density crossings; MIX uses the one between the means. MIX also reports an equal-prior component probability, $\mathcal N_1(z)/(\mathcal N_0(z)+\mathcal N_1(z))$ for fitted component densities $\mathcal N_k$, or the original logistic probability on fallback; decisions and probability metrics are evaluated separately.

\subsection{Comparators and their requirements}

Quantile matching (QNT) selects a score quantile using the training case fraction. Zheng--Chen robust scaling (ZCR), the adaptive method of \citet{zheng2026highauroc}, scales expression using the target median and interquartile range. Rank normalisation replaces each sample's expression values with within-sample ranks and applies a classifier trained on ranks. Prior adjustment re-estimates the target case fraction from prediction scores using the expectation-maximisation (EM) procedure of \citet{saerens2002adjusting}, then adjusts the threshold. Reference ComBat maps target expression onto the development reference \citep{zhang2018alternative}.

Development Platt scaling uses random out-of-fold or leave-one-study-out development predictions. Empirical-Bayes offsets use 2 or 4 labelled cases and controls, with an offset prior estimated on the development splits, excluding the held-out development study. Whole-cohort MIX is transductive: its threshold is fitted using the same unlabelled cohort it then classifies. Methods using target labels must instead be evaluated on different participants.

Score-only and supervised methods use the same held-out evaluation participants. At budgets 0, 2, 4, 8 and 16, supervised methods acquire nested prefixes of the same uniformly permuted 16-person reference pool; MIX and BG14 use its 16 unlabelled scores. All methods evaluate the identical complement. The 18-cohort primary panel contains 4 AD, 10 UC and 4 PSO cohorts. A separate nine-cohort panel reserves 32 participants and extends labels to 32; both unlabelled methods still use only the first 16 scores. Neither panel includes CD. Supervised methods use only the scores of their labelled participants.

Comparators are Gaussian-regularised intercept updating, $\ell_2$-regularised Platt scaling, labelled-subset BA-optimal threshold selection, and the existing empirical-Bayes offset. Primary likelihoods balance observed classes for BA; ordinary-likelihood sensitivities are also reported. Ten eligible development sources select global regularisation, never target evaluations. One-class subsets use finite regularised offsets; non-estimability is counted and failures retain threshold zero. With zero labels, supervised methods equal the fixed threshold.

The comparison with BG14 uses the equal-variance maximum-likelihood rule of \citet{brummer2014generative}, rather than their Bayesian predictive analysis. A free mixture weight is estimated; equal deployment priors/costs give threshold $(\mu_0+\mu_1)/2$ and sigmoid of the affine log density ratio. BG14 has no fallback. With equal variances and without its fallback to the original threshold, MIX reduces to this same rule. Pre-specified ablations add the fallback to BG14, remove it from MIX, or replace MIX's crossing with the component midpoint. Identical recorded 8/16-reference splits and seeds are reused. UPA needs the model's scores on the original study; we therefore compare only its information requirements.

\subsection{Endpoints and uncertainty}

We measure accuracy recovered through threshold adjustment and harm to cohorts with reliable original thresholds.

The in-sample best-threshold BA, $\BA^*$, is an optimistic evaluation oracle. Recovered fraction is $R=(\BA_{\rm method}-\BA_{\rm fixed})/(\BA^*-\BA_{\rm fixed})$, defined when the gap is at least 0.05. A cohort has material loss when the fixed threshold is at least 0.10 below $\BA^*$; the others are non-material. The decision rule of Stages~3 to~5 requires median MIX $R\geq0.5$ on material-loss cohorts, and at most $\max(1,\lfloor0.1N_{\rm nonmaterial}\rfloor)$ non-material cohorts losing more than 0.05 BA. This descriptive rule was fixed before scoring in each stage.

Stage-3 results use the material-loss classification computed by the frozen code (15 material, 7 non-material cohorts); an exact recount moves one boundary cohort and changes no decision (supplement). Per-cohort intervals use 2,000 class-stratified participant bootstraps with MIX refitted; pooled Stage-3/4 gain intervals use 10,000 hierarchical cohort/participant draws. Intervals for differences between methods resample whole cohorts. Equal-class Brier and log loss describe probability quality with both classes weighted equally. As a diagnostic only, labels split the BA lost at the fixed threshold into two parts: classifying each participant with the BA-maximising threshold of the other participants of the same cohort gives the part due to threshold placement, and the remainder, 1 minus that BA, reflects errors not recovered by the leave-one-out threshold adjustment, including those arising from overlapping disease and control scores and variability in threshold estimation.

For limited unlabelled data, a held-out analysis followed a pre-specified protocol. For reference sizes 8, 16, 24 and 32, eligibility requires at least eight different evaluation participants. One hundred predetermined random permutations per cohort and size select references without labels or balancing. MIX fits reference scores only, freezes its threshold, and evaluates the complement against threshold zero on exactly those participants. Whole-cohort MIX on the same complement is an explicitly transductive comparator. Single-class evaluation splits retain accuracy but have unavailable BA and equal-class scores. Repeats are averaged within cohorts before equal-cohort pooling; 95\% intervals resample cohorts 10,000 times. A common-cohort curve avoids changing composition across sizes.

\section{Results}

Across the linear and additional TabPFN analyses, score-only recalibration increased mean balanced accuracy in all eight evaluations (Fig.~\ref{fig:biological_recovery}). In the three pre-specified linear evaluations, MIX met the success criterion across new cohorts, new diseases and cross-tissue transfer (Table~\ref{tab:rule}).

\begin{table}[!tb]\centering\small\setlength{\tabcolsep}{3pt}
\begin{tabular}{@{}llrrrrc@{}}\toprule
Stage & Model & Material & Median $R$ & Harms & Kept & Met \\\midrule
3 (22) & Linear & 15 & 0.895 & 1 / 1 & 3 & Yes \\
4 (15) & Linear & 6 & 0.817 & 0 / 1 & 1 & Yes \\
5 (6) & Linear & 5 & 0.665 & 0 / 1 & 1 & Yes \\\midrule
3 (22)$^{\dagger}$ & TabPFN & 12 & 0.871 & 0 / 1 & 1 & Yes \\
4 (15)$^{\dagger}$ & TabPFN & 8 & 0.940 & 0 / 1 & 0 & Yes \\
5 (6)$^{\dagger}$ & TabPFN & 4 & 0.232 & 0 / 1 & 2 & No \\
\bottomrule\end{tabular}
\caption{Pre-specified decision rule for three linear evaluations (Stage~3, new cohorts; Stage~4, new diseases; Stage~5, new tissue; cohort counts in brackets). Material denotes cohorts with fixed-threshold BA at least 0.10 below the best threshold; median $R$ is the fraction of that gap recovered by MIX. Harms: non-material cohorts losing more than 0.05 BA / allowance. Kept indicates original thresholds retained. Success requires median $R\geq0.5$ and harms within allowance; Stage~3 uses frozen-code classification (Methods). $^{\dagger}$Additional TabPFN analysis using the same rule. Stage-5 details are in the supplement.}
\label{tab:rule}
\end{table}

\begin{figure}[!tb]
\centering\includegraphics[width=0.98\columnwidth]{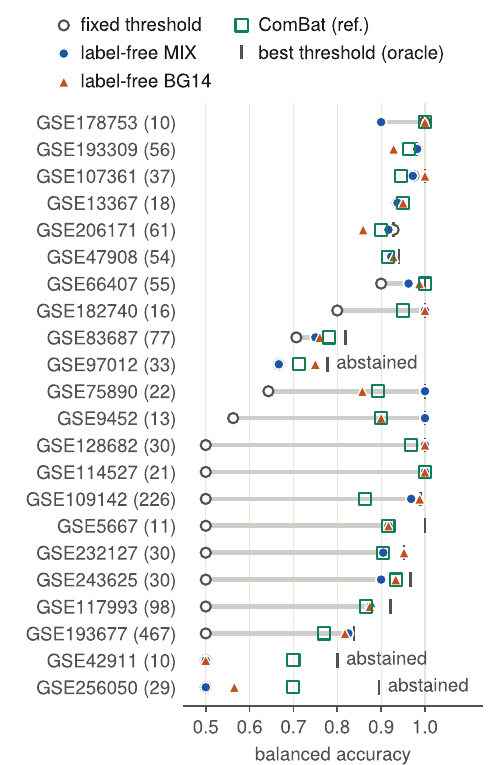}
\caption{Stage~3 BA by cohort: fixed threshold (hollow circle), MIX (filled circle), BG14$^{\dagger}$ (triangle), reference ComBat (square). Bars mark the in-sample best-threshold oracle. Participant counts are shown; MIX retained the original threshold in three cohorts.}
\label{fig:stage3}
\end{figure}

\subsection{Sources of accuracy loss}

In 10 of the 22 Stage-3 cohorts, the fixed threshold classified every participant into the same group (BA 0.50), despite strong disease discrimination in most cohorts (AUROC above 0.84 in 20 of 22). Figure~\ref{fig:decomposition} uses a label-informed leave-one-out diagnostic to distinguish loss associated with threshold placement from errors remaining after threshold adjustment. Among splits and cohorts with at least 0.10 BA loss, the median share attributed to threshold placement ranged from 0.54 to 0.80 across development through Stage~4. In Stage~5, this share was 0.42, with more error remaining after diagnostic adjustment (Supplementary Tables~S2--S4).

\subsection{Pre-specified evaluations}

Stage~3 evaluated MIX across 22 new cohorts of the original diseases, meeting both pre-specified success criteria. Among the 15 cohorts where the fixed threshold lost at least 0.10 BA, MIX recovered a median 89\% of the gain achievable with an optimally placed threshold. Only one of the seven remaining cohorts lost more than 0.05 BA: a ten-participant cohort with perfect initial classification, where BA decreased from 1.00 to 0.90. The outcome of the decision rule remained unchanged across all pre-specified sensitivity analyses and following an exact recount (Supplementary Section~S7). Across all 22 cohorts, mean BA increased from 0.68 to 0.88, a gain of $+0.20$ [0.12, 0.30] (hierarchical bootstrap; Fig.~\ref{fig:stage3}), while the number of misclassified participants decreased from 633 to 179. Probability estimates improved (Supplementary Section~S7).

\begin{figure}[!tb]
\centering\includegraphics[width=0.98\columnwidth]{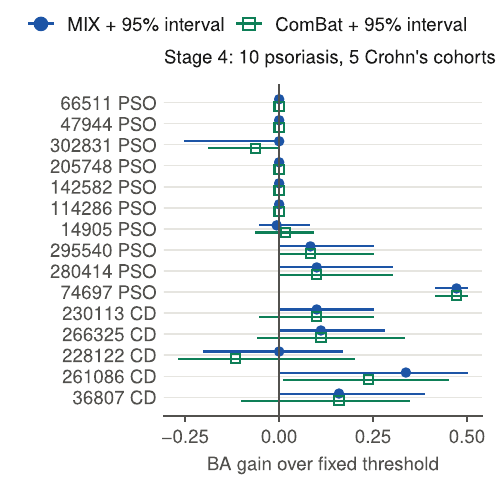}
\caption{Stage~4 BA gain over the fixed threshold: MIX (circles), reference ComBat (squares). Paired participant-bootstrap intervals use 2,000 draws with refitting (ComBat intervals$^{\dagger}$). Rows give GEO accessions without GSE and disease (PSO or CD). Pre-specified non-material-cohort harms: MIX zero, ComBat two.}
\label{fig:stage4}
\end{figure}

Stage~4 extended the evaluation to two additional diseases, psoriasis and Crohn's disease. Six of the 15 cohorts showed a fixed-threshold loss of at least 0.10 BA, including four Crohn's disease cohorts. MIX recovered a median 82\% of the achievable gain in these six cohorts, with no pre-specified harm among the remaining nine. The decision rule was met across every pre-specified sensitivity set, including the individual disease analyses. Mean BA increased from 0.83 to 0.92, a gain of $+0.09$ [0.01, 0.17] (hierarchical bootstrap; Fig.~\ref{fig:stage4}). Improvements were greatest in Crohn's disease, where BA increased from 0.63 to 0.77. In psoriasis, where the fixed threshold already performed well, BA increased from 0.93 to 0.99. The equal-class Brier score decreased from 0.15 to 0.08, improving in 14 cohorts and worsening in none.

Stage~5 investigated cross-tissue transfer by applying the unchanged Crohn's disease classifier, originally trained on colon tissue, to six ileum cohorts. Five cohorts showed a fixed-threshold loss of at least 0.10 BA. MIX again met the pre-specified decision rule, recovering a median 66\% of the achievable gain without harm (Table~\ref{tab:rule}). Mean BA increased from 0.57 to 0.72 with MIX and to 0.73 with BG14, which was also included in the Stage-5 protocol. BG14 improved accuracy in every cohort (unadjusted exact $p=0.031$). Disease discrimination was weaker in two cohorts (AUROC 0.67 and 0.75), so part of their loss lies beyond threshold adjustment (Fig.~\ref{fig:decomposition}). Cohort-level results are in Supplementary Section~S9.

\subsection{Comparison with methods requiring more information}

\begin{table*}[!t]
\centering\small\setlength{\tabcolsep}{4pt}
\begin{tabular}{@{}lccc@{\hspace{10pt}}ccc@{\hspace{10pt}}ccc@{\hspace{10pt}}ccc@{}}
\toprule
 & \multicolumn{3}{c}{Stages 1--2 (5)$^{\dagger}$} & \multicolumn{3}{c}{Stage 3 (22)} & \multicolumn{3}{c}{Stage 4 (15)} & \multicolumn{3}{c}{Stage 5 (6)$^{\dagger}$} \\
\cmidrule(r){2-4}\cmidrule(lr){5-7}\cmidrule(lr){8-10}\cmidrule(l){11-13}
Method & BA & $R_{\rm pool}$ & harm & BA & $R_{\rm pool}$ & harm & BA & $R_{\rm pool}$ & harm & BA & $R_{\rm pool}$ & harm \\
\midrule
Fixed & .726 & & & .683 & & & .827 & & & .572 & & \\
Dev.\ Platt & .832 & .53 & 0/2 & .734 & .31 & 4/7 & .602 & .11 & 9/9 & .512 & $-$.04 & 1/1 \\
QNT & .790 & .57 & 1/2 & .771 & .50 & 4/7 & .890 & .84 & 4/9 & .737 & .69 & 0/1 \\
ZCR$^{\dagger}$ & .848 & .60 & 0/2 & .864 & .73 & 1/7 & .857 & .70 & 5/9 & .648 & .53 & 1/1 \\
ComBat (ref.) & .920 & .94 & 0/2 & .888 & .80 & 0/7 & .900 & .74 & 2/9 & .710 & .59 & 0/1 \\
MIX (primary) & .925 & .95 & 0/2 & .882 & .79 & 1/7 & .917 & .80 & 0/9 & .720 & .60 & 0/1 \\
BG14$^{\dagger}$ & .906 & .85 & 0/2 & .885 & .79 & 2/7 & .914 & .78 & 0/9 & .734 & .63 & 0/1 \\
\midrule
EM prior adj.$^{\dagger}$ & .722 & .00 & 0/2 & .652 & $-$.04 & 2/7 & .810 & $-$.09 & 1/9 & .554 & $-$.07 & 0/1 \\
Rank norm.$^{\dagger}$ & .697 & .36 & 2/2 & .753 & .42 & 2/7 & .645 & $-$.24 & 7/9 & .629 & .28 & 1/1 \\
\bottomrule
\end{tabular}
\caption{Mean BA, pooled recovery ($\sum$gain/$\sum$recoverable on material-loss cohorts) and harms (>0.05 BA loss on non-material cohorts) relative to the fixed threshold. Stages~1--2 are five earlier external cohorts. $^{\dagger}$Additional analyses except Stage-5 MIX and BG14, which were pre-specified; Stage-3 pooled recovery is also additional. Development Platt uses leave-one-study-out predictions, rank normalisation uses threshold zero, and BG14 is the equal-variance rule of \citet{brummer2014generative}.}
\label{tab:methods}
\end{table*}

Score-only MIX achieved mean balanced accuracy comparable to reference ComBat, despite requiring less information (Table~\ref{tab:methods}). Across Stages~3 and~4, their mean BA differed by less than 0.02, and both paired intervals included zero (Supplementary Section~S10). In Stage~5, MIX and BG14 reached 0.72 and 0.73, respectively, compared with 0.71 for ComBat. Quantile matching, which requires the training case fraction, reached 0.74 in Stage~5 but harmed four cohorts in each of Stages~3 and~4. MIX needs only prediction scores, whereas reference ComBat needs expression data from the new study and the original training data.

\subsection{Data requirements}

To assess whether recalibration remains effective with limited unlabelled data, we fitted thresholds using scores from just 16 unlabelled reference participants and evaluated them on the other participants of each cohort. Across 18 cohorts, MIX raised mean BA from 0.72 to 0.86, a gain of $+0.14$ [0.06, 0.23] (Table~\ref{tab:integrated_reference}), close to the 0.89 it reached when fitted on the whole cohort. More reference participants helped: across nine cohorts, the mean gain rose from 0.03 with eight references to 0.12 with 32, and MIX kept the original threshold far less often (Supplementary Section~S11).

\begin{table}[!tb]\centering\small\setlength{\tabcolsep}{3pt}
\begin{tabular}{@{}lrrr@{}}\toprule
18-cohort held-out BA$^{\dagger}$ & Fixed & MIX & BG14 \\\midrule
Linear & 0.723 & 0.864 & 0.900 \\
TabPFN & 0.740 & 0.905 & 0.922 \\
\midrule
\multicolumn{4}{l}{Gain versus fixed [95\% cohort interval]} \\
Linear, MIX & \multicolumn{3}{r}{+0.141 [0.058, 0.232]} \\
Linear, BG14 & \multicolumn{3}{r}{+0.177 [0.082, 0.276]} \\
TabPFN, MIX & \multicolumn{3}{r}{+0.164 [0.080, 0.253]} \\
TabPFN, BG14 & \multicolumn{3}{r}{+0.181 [0.096, 0.268]} \\
\bottomrule\end{tabular}
\caption{Held-out evaluation: thresholds fitted on 16 unlabelled reference participants and applied to the rest of the cohort (14 Stage-3 and four Stage-4 cohorts, 100 splits per cohort; identical evaluation participants for both models). Repeats are averaged within cohort before paired cohort resampling. Unlike Fig.~\ref{fig:biological_recovery}, fitting and evaluation use different participants. $^{\dagger}$Additional analysis.}
\label{tab:integrated_reference}
\end{table}

On whole cohorts, BG14 and MIX performed alike: their mean BA differed by only 0.003 on both Stage~3 and Stage~4, with paired intervals within $\pm0.025$ (Table~\ref{tab:methods}). With only 16 unlabelled participants, BG14 was more accurate: 0.90 versus 0.86 on the same held-out participants, a paired advantage of 0.04 [0.01, 0.07], and it gave better probability estimates. Its harmful splits were slightly more frequent (7.4\% versus 4.6\%), a difference whose interval includes zero. In ablations, replacing MIX's unequal-variance crossing with BG14's simpler midpoint already raised held-out BA from 0.86 to 0.88 (Supplementary Section~S13).

In the matched 18-cohort evaluation, regularised Platt scaling was the strongest supervised update. With four labelled participants per study, it remained 0.03 BA [0.02, 0.05] below BG14 fitted on 16 unlabelled scores. Platt scaling, intercept updating and empirical-Bayes updating first reached BG14's mean with eight tested labels; labelled threshold selection required sixteen. By median cohort BA, Platt scaling required sixteen. These descriptive crossings do not establish equivalence or universal label requirements. Full budget curves, crossover uncertainty, harms and results with up to 32 labels appear in Supplementary Section~S12.

\subsection{Replication with a nonlinear model}

To examine whether recalibration extends beyond linear classifiers, we applied MIX to TabPFN predictions on the same cohorts. Mean BA increased by 0.10 in Stages~1--2, 0.12 in Stage~3, 0.13 in Stage~4 and 0.06 in Stage~5, with cohort-bootstrap intervals above zero in Stages~3--5 (Fig.~\ref{fig:biological_recovery}; exact values in Supplementary Section~S14). MIX met the decision rule in Stages~3 and~4 (Table~\ref{tab:rule}). In the ileum cohorts, MIX caused no loss in accuracy, but recovered a median 23\% of achievable gain, below the rule's 50\%, partly because it retained the original threshold in the two smallest cohorts; BG14 recovered a median 42\% (mean gain 0.09).

\section{Discussion}

Poor classification accuracy in an independent transcriptomic study does not necessarily mean that a model can no longer distinguish disease from control samples. Our results show that a substantial proportion of this apparent failure can instead arise from an unsuitable decision threshold, and that much of the lost accuracy can be recovered using unlabelled prediction scores alone. Across independent cohorts, additional disease-classification tasks and cross-tissue transfer, existing classifiers can therefore remain useful even when their original classification decisions no longer transfer reliably. Mean balanced accuracy was comparable to reference ComBat without the original training expression data. From development through Stage~4, threshold placement accounted for most lost accuracy in the typical cohort with material loss; in Stage~5, more error remained after adjustment. An exploratory pilot on the DrugOOD drug-discovery benchmark provides a contrasting negative finding: median within-assay AUROC was 0.54, threshold placement explained only about one fifth of lost BA, and MIX recovered no gain in the median assay (\citealp{ji2023drugood}; Supplementary Section~S15).

Score-only recalibration enables molecular classifier reuse across laboratories without original training data or new target labels. Whole-cohort evaluations fitted thresholds transductively using participants' scores; the separate 18-cohort held-out analysis used 16 unlabelled references and evaluated different participants. In the additional whole-cohort TabPFN analyses, MIX achieved higher mean balanced accuracy than BG14 in three of four evaluations, including new cohorts (0.912 versus 0.905) and additional diseases (0.921 versus 0.911). These findings indicate that unequal-variance recalibration can perform favourably with nonlinear classifier scores, although BG14 performed better in cross-tissue transfer and with 16 unlabelled reference scores. Neither method was superior in every setting. Target-fitted Platt scaling matched BG14 with eight labels by mean or sixteen by median cohort performance. MIX's fallback retained original thresholds for unreliable fits, with no pre-specified harm among non-material cohorts in Stages~4--5. Quantile matching and rank normalisation harmed several cohorts that the fixed threshold classified well. Combining unlabelled scores with actively selected labels is left for future work.

All gene-expression cohorts were retrospective public studies, with case fractions ranging from 18\% to 91\%. MIX retained its gains when case fractions were varied from 25\% to 75\% by subsampling the development and earlier external cohorts, but low-prevalence screening and severely imbalanced batches remain untested (Supplementary Section~S6). Controls ranged from healthy donors to surgical or cancer-adjacent tissue; some Stage-4 labels were inferred from study records, while Crohn's disease cohorts differed in intestinal location and disease activity. Stage~3 was restricted to cohorts identified by a fixed database search, and no rheumatoid-arthritis cohort qualified. Excluding ten Stage-4 cohorts with sample or label caveats left five cohorts with near-perfect fixed-threshold performance, which MIX preserved (Supplementary Section~S8). The pre-specified linear evaluations provide the primary evidence; additional analyses followed earlier results. Recalibration requires group-level scores and was not evaluated for single-patient deployment; very small or single-class batches can produce misleading fitted groups, although MIX's fallback reduces this risk. The reported equal-class probabilities are not population disease-risk estimates. Prospective evaluations across new laboratories and lower-prevalence cohorts remain necessary.

\section{Conclusion}

A transcriptomic classifier may appear to fail in a new study even when it retains the ability to distinguish disease from control samples. In such cases, the problem may lie in its inherited decision threshold rather than in the loss of discriminatory information. We show that such a threshold can be re-estimated without retraining. In three sequential, protocol-frozen linear evaluations across 43 cohorts and 2,158 participants, score-only Gaussian-mixture recalibration met pre-specified success criteria for new cohorts, additional diseases and cross-tissue transfer. Mean balanced accuracy increased from 0.68 to 0.88, 0.83 to 0.92 and 0.57 to 0.72, respectively, achieving mean performance comparable to reference expression-level batch correction from scores alone.

These findings support reusing trained classifiers when target disease labels and original training data are unavailable. In an additional held-out evaluation, BG14 fitted on scores from just 16 unlabelled participants increased mean balanced accuracy from 0.72 to 0.90, comparable by mean performance to supervised updating with eight labelled participants. The additional TabPFN analyses extended these findings to a nonlinear classifier. Threshold recalibration cannot restore lost disease discrimination, and its effectiveness depends on sufficiently informative reference cohorts. External validation should therefore distinguish threshold failure from genuine deterioration in disease discrimination before concluding that an existing classifier is unsuitable for reuse.

\section*{Data and Code Availability}
Expression data are public datasets from GEO and ArrayExpress (European Bioinformatics Institute), listed in the supplement. The DrugOOD pilot uses ChEMBL release 30 \citep{zdrazil2024chembl}, available under CC BY-SA 3.0. The code for MIX and BG14, the saved results, the figure and table scripts, the frozen protocols and a score-only demonstration are available at \url{https://github.com/daa46/}\allowbreak\mbox{\url{Recov-Transcriptomic-Class-Acc}}.

\section*{Use of AI Tools}
The authors used generative AI tools for code refactoring, language editing, proofreading, and writing data-visualization scripts. No generative AI tools were used to create or alter visual imagery directly. The authors reviewed and verified all AI-assisted outputs and take full responsibility for the content of the publication.

\bibliography{references}


\section*{Supplementary material}

# Supplementary Material for “Recovering Transcriptomic Classification Accuracy from Unlabelled Prediction Scores”


**Denali Archer**[1]**, Frederik Kelbel**[2]

[1]Department of Genetics, University of Cambridge
[2]Department of Computing, Imperial College London
daa46@cam.ac.uk, f.kelbel@ic.ac.uk


## S1 Guide to this supplement

This supplement gives the records and per-cohort results behind the main paper. Its sections follow the order of the main text, and within each section the tables and figures follow the order in which they are cited. Sections S2 and S3 give the chronology and status of every analysis and the data sources (Table S1). Section S4 gives the method details, including the mixture variant, the comparators and the sensitivity sets, and Section S5 the values behind the decomposition figure (Tables S2, S3 and S4). Section S6 covers the development and earlier external cohorts, and Sections S7, S8 and S9 the three pre-specified evaluations. The comparison with methods requiring more information is in Section S10. The data requirements are covered by the held-out reference batches (Section S11), the label budgets (Section S12) and the comparison with BG14 (Section S13), and Section S14 gives the replication with TabPFN. Section S15 reports the chemistry pilot discussed in the main paper, Section S16 additional prior-work context, and Section S17 ethics, data and code. The tables use the following abbreviations.

- **D, E:** the nine development leave-one-study-out (LOSO) boundaries; the five external cohorts of Stages 1 and 2.
- **BA, BA*:** balanced accuracy; the best BA any threshold reaches on the same participants (an oracle).
- **Material loss:** $\mathrm{BA}^* - \mathrm{BA}_{\text{fixed}} \geq 0.10$. **R:** the recovered fraction, $(\mathrm{BA}_{\text{method}} - \mathrm{BA}_{\text{fixed}})/(\mathrm{BA}^* - \mathrm{BA}_{\text{fixed}})$.
- **Fixed:** the classifier’s fixed threshold (logit 0).
- **MIX:** the label-free mixture threshold. **QNT:** quantile matching to the training case fraction. **ZCR:** Zheng–Chen robust scaling with the target’s own median and interquartile range (IQR). **CBT:** reference-batch ComBat.
- **CAL-1, CAL-2:** Platt scaling from development data, fitted on random out-of-fold predictions or cross-fitted across studies. **T-3:** the threshold that maximises the worst development study’s BA.
- **EM:** label-shift prior adjustment by expectation-maximisation.
- **P-EXP, P-PCA, P-RANK:** the classifier on standardised expression, on 10 principal components and on within-sample ranks.
- **PH-1 to PH-6:** the numbered post hoc analyses of Stage 3.

## S2 Chronology and analysis status

Five evaluations were each scored once under a protocol fixed before their outcomes: Stage 1, Stage 2 (its protocol fixed after the Stage-1 outcomes), Stage 3 (22 cohorts), Stage 4 (15 cohorts of two new diseases, decided after Stage 3) and Stage 5 (the linear classifier on six ileum cohorts, with the fixed threshold, MIX and BG14). Design choices, namely the mixture variant, the empirical-Bayes prior and the alarm cut-off, were made on the development splits. All other analyses reported here were added after the outcomes they build on were known, each under a plan recorded before its computation: new methods on E; the Stage-3 summaries PH-1 to PH-6; prior adjustment and single-class batches; the finer case-fraction and batch-size grid; rank normalisation and ZCR on Stages 3 and 4, prior adjustment on Stage 4, the Stage-4 summaries, psoriasis models without one study and the chemistry pilot; the held-out reference batches and label budgets; BG14 on Stages 3 and 4 and the held-out splits, with its ablations, and the label-budget comparison with BG14; TabPFN on Stages 3 to 5; and BG14 and TabPFN on E, ComBat intervals on Stage 4 and the comparators on Stage 5.

**Stage 3 integrity.** The protocol and the scoring code were frozen with SHA-256 fingerprints before scoring. A rehearsal of the identical code on E reproduced all 38 recorded BA values, the E decision outcome and the alarm flags. Predictions were written and hashed before any label was read, and a safeguard refused any second scoring run.

**Post hoc Stage 3** (Table S8). PH-1 to PH-3 were planned after the one-shot result. PH-4 to PH-6 were added after PH-2 showed the median recovered fraction to be unstable. A MIX→CBT cascade (PH-6) was specified after Stage-3 outcomes were known and is reported as a hypothesis only.

**Finer sensitivity grid.** Case fractions 0.25–0.75 in steps of 0.05 and batch sizes 4–24 in steps of 2, computed under a plan recorded beforehand, with the same design, estimators, draws and seed family as the pre-specified levels shown in Figure S1.

**Deviations.** The TabPFN v2 checkpoint was pinned before any TabPFN output existed. During blind Stage-3 preparation, one cohort (GSE47908) was first excluded by a mis-specified overlap check that matched against screened-but-unused candidates instead of the 14 used sources; it was restored before any scoring.

## S3 Data sources and preparation

Table S1 lists all sources. Stage-3 candidates came from fixed GEO queries run on 27 Oct 2026 (703 records), and eligibility was decided from metadata only. A broader search on 28 Oct 2026 found four UC series that were public at the time but missed by these queries: GSE166925, which was eligible, and GSE228122, GSE230524 and GSE282165, which needed clarification. None was added to Stage 3, which is therefore a query-defined sample. The rules were: the disease contrast as defined in the paper; at least five participants per class; recoverable participant grouping; no GSM or participant overlap with any of the 14 earlier sources, with deposits from the same centre as an earlier source excluded unless their participants were demonstrably distinct (two accepted cohorts that share a laboratory or investigator are flagged); single-channel measurements, with two-colour log-ratios excluded; and class-uniform processing, re-processing from raw files where possible. At least 80% coverage of the fixed gene list was then checked during preparation; two cohorts failed it. RNA-seq cohorts deposited only as TPM/FPKM/RPKM used $\log_2(x+1)$ and are flagged; a sensitivity set removes them. The mixed microarray platforms follow the pre-specified scale rule. Feature matrices were label-free; labels were kept only in per-cohort decision files. The GSE12021 controls are joint-trauma synovium rather than healthy donors, and GSE55235 lacks participant identifiers, so its samples stand in for participants.

**Attribution to the original data-generating studies.** The development sources are GSE55235 (Woetzel et al. 2014), GSE77298 (Broeren et al. 2016), GSE89408 (Guo et al. 2017; Walsh et al. 2017), GSE6012 (Olsson et al. 2006), GSE32924 (Suárez-Fariñas et al. 2011), GSE36842 (Gittler et al. 2012), GSE38713 (Planell et al. 2013), GSE75214 (Vancamelbeke et al. 2017), and GSE87466 (Li et al. 2018). Earlier external sources are GSE12021 (Huber et al. 2008), GSE60709 (Rodríguez et al. 2014), GSE53306 (Zhao et al. 2015), GSE121212 (Tsoi et al. 2019), and GSE224758 (Lo et al. 2024). The later source tables list every GEO accession, through which each deposited record links to its original publication.

## S4 Method details

**Mixture variant.** Three variants were compared on the 18 D boundary–pipeline pairs by a rule declared before running: a weighted posterior of 0.5 (V1), equal component density (V2) and tied variance with a midpoint threshold (V3). V1 and V2 tied (within 0.005), and the simpler V2 was chosen. On D, V2 raised mean BA from 0.804 to 0.928.

**Mathematical background.** For predicted-case region $A$, balanced accuracy is $1/2 + (1/2) \int_A (p_1 - p_0)$, so its unrestricted optimum depends on the class-conditional densities, not on the share of cases in the cohort. For Gaussian components, equal-density points solve

$$\tfrac{1}{2}(\sigma_0^{-2} - \sigma_1^{-2})t^2 + (\mu_1\sigma_1^{-2} - \mu_0\sigma_0^{-2})t + \tfrac{\mu_0^2}{2\sigma_0^2} - \tfrac{\mu_1^2}{2\sigma_1^2} + \tfrac{1}{2}\log(\sigma_0^2/\sigma_1^2) = 0.$$

Unequal variances allow two crossings. MIX uses the crossing between the two means, which gives a single threshold. Its equal-prior component probability can therefore cross 0.5 a second time, far in one tail; decisions always use the single threshold. Before moving the threshold, MIX checks the fitted weights and separation; that the higher-mean component holds the cases is an assumption of the method (main text, Methods).

**Empirical-Bayes offset.** The prior is $\mathcal{N}(0.416, 27.82)$ for expression, estimated from the D LOSO offsets; on D, the evaluated boundary is left out.

**Alarm.** $c = 1.542$ maximised Youden's $J$ (0.667) on D. On E (post hoc), it flagged 6 of 8 material-loss boundary–pipeline pairs, with 1 false alarm in 2. The alarm is off whenever MIX abstains.

**Stage-3 comparators.** These were fixed in the protocol: the original Stage-1/2 pipeline's development-derived CAL-2; QNT, with the development case fraction (AD 0.476, UC 0.796); and CBT, reference-batch ComBat (inmoose 0.9.1) against all development samples of the task.

**Pre-specified Stage-3 sensitivity sets.** These were: cohort size of at least 16 participants, or fewer; without GSE97012, whose scan batch is confounded with class; GSE193309 restricted to baseline visits; one cohort per related centre, keeping the lowest accession; without non-count-normalised RNA-seq; and a PCA representation.

## S5 Where accuracy is lost

This section gives the values behind the main-text decomposition figure for every development split and cohort.

**Where accuracy is lost.** Table S2 gives the values for the 36 boundaries of D, E and Stage 3; Stage 4 and Stage 5 are in Tables S3 and S4. The main-text decomposition figure displays all 57. Development informed design choices. At nine boundaries the refitted threshold was worse; the figure draws their full loss as ranking, and the tables keep the signed values.

| Stage | Task | Accession | Cases | Controls | Platform | Coverage | Notes |
| --- | --- | --- | --- | --- | --- | --- | --- |
| D | UC | GSE38713 | 15 | 13 | GPL570 | 1.000 | |
| D | UC | GSE75214 | 74 | 11 | GPL6244 | 1.000 | |
| D | UC | GSE87466 | 87 | 21 | GPL13158 | 1.000 | |
| D | AD | GSE32924 | 13 | 8 | GPL570 | 1.000 | |
| D | AD | GSE36842 | 7 | 15 | GPL570 | 1.000 | |
| D | AD | GSE6012 | 10 | 10 | GPL96 | 1.000 | |
| D | RA | GSE55235 | 10 | 10 | GPL96 | 1.000 | |
| D | RA | GSE77298 | 16 | 6 | GPL570 | 1.000 | |
| D | RA | GSE89408 | 152 | 28 | GPL11154 | 1.000 | |
| E (Stage 1) | UC | GSE53306 | 12 | 12 | GPL14951 | 0.901 | |
| E (Stage 1) | AD | GSE60709 | 12 | 14 | GPL6947 | 0.949 | |
| E (Stage 1) | RA | GSE12021 | 12 | 9 | GPL96 | 1.000 | |
| E (Stage 2) | UC | GSE224758 | 16 | 6 | GPL16791 | 0.961 | |
| E (Stage 2) | AD | GSE121212 | 27 | 38 | GPL16791 | 0.873 | |
| Stage 3 (excluded) | UC | GSE1710 | 10 | 11 | GPL284 | 0.576 | excluded: coverage < 0.80 |
| Stage 3 | AD | GSE5667 | 6 | 5 | GPL96 | 1.000 | 5 controls |
| Stage 3 | UC | GSE9452 | 8 | 5 | GPL570 | 1.000 | 5 controls |
| Stage 3 | UC | GSE13367 | 8 | 10 | GPL570 | 1.000 | |
| Stage 3 | UC | GSE42911 | 5 | 5 | GPL15207 | 0.965 | 5/5 minimum, paediatric |
| Stage 3 | UC | GSE47908 | 39 | 15 | GPL570 | 1.000 | initially excluded by a mis-specified overlap check; corrected before scoring (Section S2) |
| Stage 3 | UC | GSE66407 | 40 | 15 | GPL19833 | 0.902 | repeat biopsies, custom CDF |
| Stage 3 | AD | GSE75890 | 14 | 8 | GPL17692 | 0.946 | |
| Stage 3 | UC | GSE83687 | 28 | 49 | GPL16791 | 0.868 | surgical controls, surgical tissue, non-count |
| Stage 3 | UC | GSE97012 | 6 | 27 | GPL13607 | 0.842 | re-processed, repeat biopsies, scan batch = class |
| Stage 3 | AD | GSE107361 | 19 | 18 | GPL570 | 1.000 | paediatric, dev. lab, paediatric rows only |
| Stage 3 | UC | GSE109142 | 206 | 20 | GPL16791 | 0.929 | paediatric, non-count |
| Stage 3 | UC | GSE114527 | 15 | 6 | GPL14951 | 0.959 | |
| Stage 3 | UC | GSE117993 | 43 | 55 | GPL16791 | 0.929 | paediatric, non-count, un-baselined |
| Stage 3 | UC | GSE128682 | 14 | 16 | GPL21697 | 0.927 | |
| Stage 3 | UC | GSE178753 | 5 | 5 | GPL30304 | 0.980 | 5/5 minimum |
| Stage 3 | AD | GSE182740 | 10 | 6 | GPL570 | 1.000 | dev. investigator |
| Stage 3 | AD | GSE193309 | 28 | 28 | GPL24676 | 0.896 | repeat biopsies, gene-filtered deposit |
| Stage 3 | UC | GSE193677 | 231 | 236 | GPL16791 | 0.961 | repeat biopsies, half-integer counts |
| Stage 3 | UC | GSE206171 | 42 | 19 | GPL19211 | 0.897 | repeat biopsies, custom CDF |
| Stage 3 (excluded) | UC | GSE222070 | 17 | 10 | GPL23934 | 0.654 | FFPE AmpliSeq, log-CPM deposit; excluded: coverage < 0.80 |
| Stage 3 | AD | GSE232127 | 21 | 9 | GPL24676 | 0.972 | |
| Stage 3 | UC | GSE243625 | 15 | 15 | GPL16791 | 0.927 | non-count |
| Stage 3 | AD | GSE256050 | 23 | 6 | GPL24676 | 0.938 | non-count, elderly controls |

Table S1: All 38 data sources (participants per class). D: development leave-one-study-out boundaries; E: external Stages 1–2; Stage 3: protocol-frozen, one-shot evaluation of retrospective cohorts. Coverage = fraction of the task’s fixed gene list mapped in the study; it is 1 for the development studies by construction, because the list is the set of genes they share. Flags were recorded during blind preparation.

## S6 Development and external cohorts

These tables hold the per-boundary results on the development (D) and external (E) cohorts. D results are development evidence; E results are post hoc.

**Repairs on the external cohorts.** Table S5 gives the BA of every repair on the five external cohorts, each fitted on the whole unlabelled cohort. Post hoc, the equal-variance rule BG14, fitted with the same estimator and seed rule as on Stages 3 and 4, reached mean BA 0.906 on these cohorts (MIX 0.925; fixed 0.726).

**Case fraction and batch size.** Figure S1 shows mean BA at every case fraction and batch size, including the pre-specified levels. On D and E, varying target case fractions from 0.25 to 0.75 changed QNT’s mean BA by 0.18–0.19 per boundary on average, against 0.03–0.08 for MIX and approximately 0.06 for ComBat. At batch size six, MIX abstained in over 90% of draws.

**Single-class batches (post hoc).** When the unlabelled batch contained only cases or only controls (the 14 D and E boundaries, batches of 6 to 16), MIX abstained in 58% to 99.9% of draws and lost more than 0.05 accuracy in at most 17%, whereas CBT, QNT and ZCR, which cannot abstain, did so in 51% to 88%.

| Set | Boundary | AUROC | BA fixed | BA thr (LOO) | BA* | Placement | Ranking res. |
|---|---|---|---|---|---|---|---|
| D | GSE38713 | 1.000 | 0.923 | 1.000 | 1.000 | 0.077 | 0.000 |
| D | GSE75214 | 1.000 | 0.514 | 1.000 | 1.000 | 0.486 | 0.000 |
| D | GSE87466 | 0.995 | 0.954 | 0.947 | 0.971 | -0.007 | 0.053 |
| D | GSE32924 | 1.000 | 1.000 | 1.000 | 1.000 | 0.000 | 0.000 |
| D | GSE36842 | 1.000 | 0.857 | 0.967 | 1.000 | 0.110 | 0.033 |
| D | GSE6012 | 1.000 | 0.750 | 0.950 | 1.000 | 0.200 | 0.050 |
| D | GSE55235 | 0.980 | 0.500 | 0.950 | 0.950 | 0.450 | 0.050 |
| D | GSE77298 | 0.875 | 0.698 | 0.802 | 0.885 | 0.104 | 0.198 |
| D | GSE89408 | 0.879 | 0.579 | 0.828 | 0.846 | 0.249 | 0.172 |
| E | GSE224758 | 0.948 | 0.500 | 0.854 | 0.938 | 0.354 | 0.146 |
| E | GSE53306 | 1.000 | 0.917 | 1.000 | 1.000 | 0.083 | 0.000 |
| E | GSE121212 | 0.997 | 0.963 | 0.923 | 0.974 | -0.039 | 0.077 |
| E | GSE60709 | 0.774 | 0.500 | 0.732 | 0.810 | 0.232 | 0.268 |
| E | GSE12021 | 0.991 | 0.750 | 0.903 | 0.958 | 0.153 | 0.097 |
| Stage 3 | GSE107361 | 1.000 | 0.974 | 0.972 | 1.000 | -0.001 | 0.028 |
| Stage 3 | GSE109142 | 0.995 | 0.500 | 0.965 | 0.990 | 0.465 | 0.035 |
| Stage 3 | GSE114527 | 1.000 | 0.500 | 1.000 | 1.000 | 0.500 | 0.000 |
| Stage 3 | GSE117993 | 0.954 | 0.500 | 0.900 | 0.921 | 0.400 | 0.100 |
| Stage 3 | GSE128682 | 1.000 | 0.500 | 1.000 | 1.000 | 0.500 | 0.000 |
| Stage 3 | GSE13367 | 0.988 | 0.938 | 0.887 | 0.950 | -0.050 | 0.113 |
| Stage 3 | GSE178753 | 1.000 | 1.000 | 1.000 | 1.000 | 0.000 | 0.000 |
| Stage 3 | GSE182740 | 1.000 | 0.800 | 1.000 | 1.000 | 0.200 | 0.000 |
| Stage 3 | GSE193309 | 0.999 | 0.982 | 0.964 | 0.982 | -0.018 | 0.036 |
| Stage 3 | GSE193677 | 0.844 | 0.500 | 0.832 | 0.838 | 0.332 | 0.168 |
| Stage 3 | GSE206171 | 0.962 | 0.929 | 0.902 | 0.929 | -0.026 | 0.098 |
| Stage 3 | GSE232127 | 0.989 | 0.500 | 0.897 | 0.952 | 0.397 | 0.103 |
| Stage 3 | GSE243625 | 0.938 | 0.500 | 0.900 | 0.967 | 0.400 | 0.100 |
| Stage 3 | GSE256050 | 0.899 | 0.500 | 0.790 | 0.895 | 0.290 | 0.210 |
| Stage 3 | GSE42911 | 0.640 | 0.500 | 0.700 | 0.800 | 0.200 | 0.300 |
| Stage 3 | GSE47908 | 0.973 | 0.923 | 0.928 | 0.941 | 0.005 | 0.072 |
| Stage 3 | GSE5667 | 1.000 | 0.500 | 0.917 | 1.000 | 0.417 | 0.083 |
| Stage 3 | GSE66407 | 1.000 | 0.900 | 0.988 | 1.000 | 0.088 | 0.012 |
| Stage 3 | GSE75890 | 1.000 | 0.643 | 1.000 | 1.000 | 0.357 | 0.000 |
| Stage 3 | GSE83687 | 0.883 | 0.707 | 0.819 | 0.819 | 0.112 | 0.181 |
| Stage 3 | GSE9452 | 1.000 | 0.562 | 1.000 | 1.000 | 0.438 | 0.000 |
| Stage 3 | GSE97012 | 0.753 | 0.667 | 0.694 | 0.778 | 0.028 | 0.306 |

Table S2: Where accuracy is lost (P-EXP) at the 36 boundaries of D, E and Stage 3; leave-one-participant-out diagnostics. BA thr (LOO): BA with a threshold refitted on the other participants. Placement: that BA minus BA at the fixed threshold. Ranking res.: one minus that refitted BA. D: development evidence; E: post hoc; Stage 3: post hoc diagnostic of the one-shot scores (PH-1). Stage 4 is in Table S3.

# S7 Stage 3

Table S6 gives the one-shot result for each of the 22 cohorts. Table S7 gives the pre-specified decision on the primary set and on every sensitivity set, and Table S8 the post hoc summaries.

**Probability quality.** The equal-class Brier score fell from 0.285 at the fixed threshold to 0.103 after MIX, a mean paired difference of $-0.183$ $[-0.265, -0.102]$ (10,000-draw cohort bootstrap); 15 cohorts improved and 3 worsened by more than 0.01 (exact sign test $p = 0.008$).

**Alarm.** Under frozen code, the pre-specified alarm flagged 10 of the 15 material-loss cohorts, with no false alarm among the other 7 (exact recount below: 10 of 16 and 0 of 6). Neither the alarm nor mixture separation verifies that the scores still rank cases above controls.

**Flagged Stage-3 subgroups** (pre-specified for separate reporting). Paediatric: GSE109142, $R$ 0.96 (0.500$\rightarrow$0.968); GSE117993, $R$ 0.89 (0.500$\rightarrow$0.876); GSE107361, non-material (0.974$\rightarrow$0.972); GSE42911, abstained (0.500). Surgical controls: GSE83687, $R$ 0.39 (0.707$\rightarrow$0.750). Elderly-only controls: GSE256050, abstained (0.500; $\mathrm{BA}^*$ 0.895). Re-processed or checked under the pre-specified re-processing rule: GSE97012, abstained; GSE117993, as above. Shared laboratory or investigator with development: GSE107361, as above; GSE182740, $R$ 1.00 (0.800$\rightarrow$1.000).

**Erratum: a cohort on the material-loss boundary.** Material loss is defined as $\mathrm{BA}^* - \mathrm{BA}_{\text{fixed}} \geq 0.10$. GSE66407 has fixed-threshold BA $(32/40 + 15/15)/2 = 0.900$ and $\mathrm{BA}^* = 1.000$, so its gap is exactly 0.10. The frozen scorer compares in floating point, where $1.0 - 0.9 < 0.10$, and classified it as non-material. In the PCA sensitivity set, GSE243625, also exactly

| Task | Cohort | AUROC | BA fixed | BA thr (LOO) | BA* | Placement | Ranking res. | Material loss |
|---|---|---|---|---|---|---|---|---|
| PSO | GSE114286 | 1.000 | 1.000 | 1.000 | 1.000 | 0.000 | 0.000 | no |
| PSO | GSE142582 | 1.000 | 1.000 | 1.000 | 1.000 | 0.000 | 0.000 | no |
| PSO | GSE14905 | 0.997 | 0.952 | 0.922 | 0.976 | -0.030 | 0.078 | no |
| PSO | GSE205748 | 1.000 | 1.000 | 1.000 | 1.000 | 0.000 | 0.000 | no |
| PSO | GSE280414 | 1.000 | 0.900 | 1.000 | 1.000 | 0.100 | 0.000 | yes |
| PSO | GSE295540 | 1.000 | 0.917 | 1.000 | 1.000 | 0.083 | 0.000 | no |
| PSO | GSE302831 | 1.000 | 1.000 | 1.000 | 1.000 | 0.000 | 0.000 | no |
| PSO | GSE47944 | 1.000 | 1.000 | 1.000 | 1.000 | 0.000 | 0.000 | no |
| PSO | GSE66511 | 1.000 | 1.000 | 1.000 | 1.000 | 0.000 | 0.000 | no |
| PSO | GSE74697 | 1.000 | 0.500 | 0.941 | 1.000 | 0.441 | 0.059 | yes |
| CD | GSE228122 | 0.611 | 0.583 | 0.467 | 0.667 | -0.117 | 0.533 | no |
| CD | GSE230113 | 1.000 | 0.850 | 0.900 | 1.000 | 0.050 | 0.100 | yes |
| CD | GSE261086 | 0.950 | 0.550 | 0.725 | 0.887 | 0.175 | 0.275 | yes |
| CD | GSE266325 | 0.914 | 0.611 | 0.833 | 0.889 | 0.222 | 0.167 | yes |
| CD | GSE36807 | 0.736 | 0.538 | 0.769 | 0.769 | 0.231 | 0.231 | yes |

Table S3: Where accuracy is lost on the 15 Stage-4 cohorts (P-EXP): the values behind the Stage-4 panel of the main-text decomposition figure, computed post hoc from the stored one-shot scores with the leave-one-participant-out diagnostics of Table S2. Columns as in that table.

| Cohort | AUROC | BA fixed | BA thr (LOO) | BA* | Placement | Ranking res. | Material loss |
|---|---|---|---|---|---|---|---|
| E-MTAB-5790 | 0.670 | 0.500 | 0.604 | 0.681 | 0.104 | 0.396 | yes |
| E-MTAB-6593 | 0.750 | 0.500 | 0.812 | 0.812 | 0.312 | 0.188 | yes |
| GSE186582 | 0.899 | 0.625 | 0.781 | 0.821 | 0.156 | 0.219 | yes |
| GSE199906 | 0.900 | 0.809 | 0.781 | 0.849 | -0.028 | 0.219 | no |
| GSE215924 | 0.954 | 0.500 | 0.887 | 0.950 | 0.387 | 0.113 | yes |
| GSE68570 | 0.900 | 0.500 | 0.633 | 0.833 | 0.133 | 0.367 | yes |

Table S4: Where accuracy is lost on the six Stage-5 cohorts (linear Crohn's-disease classifier, fixed threshold): the values behind the Stage-5 panel of the main-text decomposition figure, from the leave-one-participant-out diagnostics of the Stage-5 protocol. Columns as in Table S2. Threshold placement accounts for a median 0.42 of the loss in the five material-loss cohorts.

| Cohort | Fixed | CAL-1 | CAL-2 | T-3 | QNT | ZCR | CBT | MIX | MIX−fixed 95% CI |
|---|---|---|---|---|---|---|---|---|---|
| GSE12021 | 0.750 | 0.889 | 0.944 | 0.903 | 0.722 | 0.611 | 0.903 | 0.944 | [-0.014, 0.333] |
| GSE121212 | 0.963 | – | 0.944 | 0.963 | 0.947 | 0.955 | 0.950 | 0.963 | [-0.037, 0.000] |
| GSE224758 | 0.500 | 0.812 | 0.812 | 0.656 | 0.802 | 0.906 | 0.938 | 0.906 | [0.073, 0.500] |
| GSE53306 | 0.917 | 0.958 | 0.958 | 1.000 | 0.708 | 0.958 | 1.000 | 1.000 | [0.000, 0.167] |
| GSE60709 | 0.500 | – | 0.500 | 0.500 | 0.768 | 0.810 | 0.810 | 0.810 | [0.000, 0.423] |

Table S5: Native-batch BA on the five external cohorts (P-EXP; post hoc to E). CAL-1 for AD was not estimable (separation). The interval refits MIX in every bootstrap draw.

on the boundary, happened to be counted as material.

The numbers computed by the frozen code remain the primary record: 15 material and 7 non-material cohorts. Unless explicitly labelled exact, *every Stage-3 material/non-material summary, table and figure in this supplement uses that frozen-code convention*, including post-hoc method comparisons and their harm denominators. Recomputing under the written rule from unchanged predictions changes no decision (Table S9). Under the exact rule, the alarm flags 10 of 16 material-loss cohorts with no false alarm among 6, MIX acts in 13 of 16, and the median threshold-placement share is 0.82. No sensitivity decision changes. The added cohort's $R$ is above 0.5 (0.625; 0.75 with PCA), and it had no harm. No D or E boundary lies on the 0.10 boundary. An independent recount of all primary EXP and PCA memberships in exact rational arithmetic appears in Table S9.

## S8 Stage 4: new diseases

Stage 4 tested whether the frozen method generalises to diseases it was never developed on. It was decided after the Stage-3 outcome, and its decisions were recorded before any Stage-4 data were downloaded.

**Tasks.** The two tasks were lesional psoriatic skin versus healthy-donor skin (PSO), and Crohn's disease colonic or rectal mucosa versus non-IBD control mucosa of any disease activity (CD). Both were chosen from metadata counts in a feasibility

| Cohort | n | AUROC | BA* | Fixed | MIX | MIX−fixed 95% CI | CBT | QNT | CAL-2 | MIX action | Alarm |
|---|---|---|---|---|---|---|---|---|---|---|---|
| GSE107361 | 37 | 1.000 | 1.000 | 0.974 | 0.972 | [-0.083, 0.079] | 0.946 | 0.974 | 0.868 | acted | no |
| GSE109142 | 226 | 0.995 | 0.990 | 0.500 | 0.968 | [0.425, 0.495] | 0.864 | 0.937 | 0.731 | acted | yes |
| GSE114527 | 21 | 1.000 | 1.000 | 0.500 | 1.000 | [0.500, 0.500] | 1.000 | 0.917 | 0.967 | acted | yes |
| GSE117993 | 98 | 0.954 | 0.921 | 0.500 | 0.876 | [0.314, 0.459] | 0.865 | 0.661 | 0.779 | acted | yes |
| GSE128682 | 30 | 1.000 | 1.000 | 0.500 | 1.000 | [0.500, 0.500] | 0.969 | 0.688 | 0.750 | acted | yes |
| GSE13367 | 18 | 0.988 | 0.950 | 0.938 | 0.938 | [-0.062, 0.012] | 0.950 | 0.700 | 0.750 | acted | no |
| GSE178753 | 10 | 1.000 | 1.000 | 1.000 | 0.900 | [-0.100, 0.000] | 1.000 | 0.700 | 0.800 | acted | no |
| GSE182740 | 16 | 1.000 | 1.000 | 0.800 | 1.000 | [0.050, 0.350] | 0.950 | 0.900 | 0.750 | acted | yes |
| GSE193309 | 56 | 0.999 | 0.982 | 0.982 | 0.982 | [-0.054, 0.018] | 0.964 | 0.982 | 0.982 | acted | no |
| GSE193309__baseline | 55 | 0.991 | 0.982 | 0.982 | 0.964 | [-0.054, 0.000] | 0.946 | 0.964 | 0.982 | acted | no |
| GSE193677 | 467 | 0.844 | 0.838 | 0.500 | 0.825 | [0.275, 0.358] | 0.769 | 0.590 | 0.593 | acted | yes |
| GSE206171 | 61 | 0.962 | 0.929 | 0.929 | 0.917 | [-0.107, 0.000] | 0.900 | 0.766 | 0.792 | acted | no |
| GSE232127 | 30 | 0.989 | 0.952 | 0.500 | 0.905 | [0.310, 0.500] | 0.905 | 0.833 | 0.500 | acted | yes |
| GSE243625 | 30 | 0.938 | 0.967 | 0.500 | 0.900 | [0.300, 0.500] | 0.933 | 0.633 | 0.833 | acted | yes |
| GSE256050 | 29 | 0.899 | 0.895 | 0.500 | 0.500 | [0.000, 0.478] | 0.699 | 0.699 | 0.500 | abstained | no |
| GSE42911 | 10 | 0.640 | 0.800 | 0.500 | 0.500 | [-0.200, 0.400] | 0.700 | 0.500 | 0.500 | abstained | no |
| GSE47908 | 54 | 0.973 | 0.941 | 0.923 | 0.923 | [-0.067, 0.051] | 0.915 | 0.821 | 0.874 | acted | no |
| GSE5667 | 11 | 1.000 | 1.000 | 0.500 | 0.917 | [0.000, 0.500] | 0.917 | 0.917 | 0.500 | acted | yes |
| GSE66407 | 55 | 1.000 | 1.000 | 0.900 | 0.963 | [-0.012, 0.137] | 1.000 | 0.867 | 0.988 | acted | no |
| GSE75890 | 22 | 1.000 | 1.000 | 0.643 | 1.000 | [0.000, 0.464] | 0.893 | 0.893 | 0.571 | acted | yes |
| GSE83687 | 77 | 0.883 | 0.819 | 0.707 | 0.750 | [-0.015, 0.174] | 0.781 | 0.663 | 0.531 | acted | no |
| GSE9452 | 13 | 1.000 | 1.000 | 0.562 | 1.000 | [0.000, 0.500] | 0.900 | 0.800 | 1.000 | acted | no |
| GSE97012 | 33 | 0.753 | 0.778 | 0.667 | 0.667 | [-0.176, 0.185] | 0.713 | 0.528 | 0.593 | abstained | no |

Table S6: Stage-3 one-shot results per cohort (frozen protocol). BA* is the in-sample best-threshold oracle. GSE193309__baseline is the pre-specified baseline-visit sensitivity version. GSE66407 lies exactly on the 0.10 material-loss boundary; the erratum in Section S7 gives the exact-rule recount, under which every decision is unchanged.

| Set | Cohorts | Material-loss | Median R | Harms / allowance | Confirmed |
|---|---|---|---|---|---|
| Primary (all 22) | 22 | 15 | 0.895 | 1/1 | yes |
| $\geq 16$ participants | 18 | 12 | 0.925 | 0/1 | yes |
| $< 16$ participants | 4 | 3 | 0.833 | 1/1 | yes |
| Without GSE97012 | 21 | 14 | 0.925 | 1/1 | yes |
| GSE193309, baseline visits only | 22 | 15 | 0.895 | 1/1 | yes |
| One per related centre | 17 | 13 | 0.895 | 1/1 | yes |
| Without TPM/FPKM/RPKM | 17 | 10 | 0.980 | 1/1 | yes |
| PCA representation | 22 | 12 | 0.891 | 1/1 | yes |

Table S7: Pre-specified decision quantities on the primary set and every pre-specified sensitivity set (Stage 3), as computed by the frozen code. GSE66407 lies exactly on the 0.10 material-loss boundary; the erratum in Section S7 gives the exact-rule recount, under which every decision is unchanged.

| Plan | Summary | Estimate | 95% interval |
|---|---|---|---|
| PH-2 | Mean $\Delta$BA, all 22 (hierarchical bootstrap) | 0.199 | [0.120, 0.297] |
| PH-2 | Mean $\Delta$BA, 15 material-loss | 0.295 | [0.207, 0.396] |
| PH-2 | Improved / unchanged / worsened (sign test p=0.0018) | 13/8/1 | |
| PH-2 | Median R, material-loss (pre-specified statistic) | 0.895 | [0.386, 1.000] |
| PH-4 | Mean R, material-loss | 0.719 | [0.510, 0.897] |
| PH-4 | Pooled R, material-loss | 0.793 | [0.623, 0.938] |
| PH-5 | Median R where MIX acted (12/15) | 0.958 | [0.875, 1.000] |
| PH-5 | Pooled R where MIX acted | 0.927 | [0.789, 0.976] |
| PH-3 | Variant V1 / V3 median R (unselected on D) | 0.895 / 0.889 | |
| PH-6 | Hypothesis only: MIX$\rightarrow$CBT cascade, mean BA (22) / pooled R | 0.902 / 0.873 | |

Table S8: Post hoc Stage-3 summaries on the material-loss classification computed by the frozen code (15 cohorts). Their chronology is in Section S2, and the exact-rule values are in the erratum (Section S7).

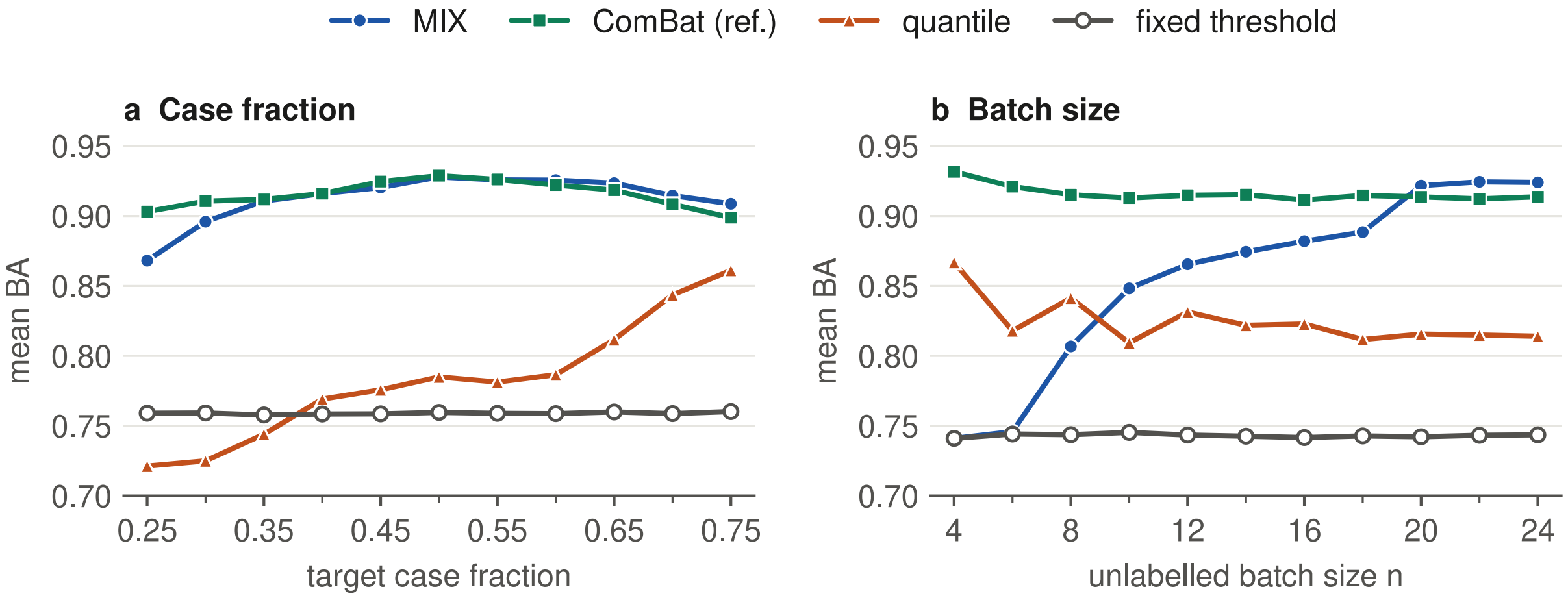


Figure S1: Transductive case-fraction and batch-size sensitivity on D (development) and E (post hoc). The case-fraction panel uses the 11 boundaries feasible at every level. Each method is refitted on each subsample. These are distinct from the independent-batch experiment.

| Repr. | Convention | Material | Non-material | Median $R$ | Harms | Pooled $R$ |
|---|---|---:|---:|---:|---:|---:|
| EXP | Frozen | 15 | 7 | 0.895 | 1 | 0.793 |
| EXP | Exact | 16 | 6 | 0.893 | 1 | 0.790 |
| PCA | Frozen | 12 | 10 | 0.891 | 1 | 0.809 |
| PCA | Exact | 13 | 9 | 0.833 | 1 | 0.807 |

Table S9: Stage-3 numerical audit of saved predictions using exact rational BA and the exact best-threshold oracle. Frozen means original floating-code membership; exact means the written gap rule $\geq 0.10$. Harms are strict losses $> 0.05$ on that convention's non-material cohorts. No original prediction, result file or protocol is changed. Both representations still meet the descriptive rule; the PCA change is also disclosed.

screen; no outcome on these diseases was available.

**Development.** The three largest eligible studies per task (Table S10). The original pipeline was used: pooled class-balanced L2 logistic regression with $C = 0.1$, standardised expression, and PCA-10 as a sensitivity analysis. The task gene lists were frozen before test preparation: PSO 18,649 genes, CD 17,880. GSE230524 had no gene identifiers and was replaced by the next largest eligible study, GSE166925. GSE13355 was used as deposited (batch- and sex-adjusted residuals). In leave-one-study-out development, 5 of 6 boundaries per representation had material loss.

**Test preparation.** Blind and under the Stage-3 rules: labels only in decision files, label-free feature matrices, and identity audits against all earlier sources. The same-lab rule excluded eight candidates (seven PSO, one CD). Three failed technical checks. Fifteen cohorts remained: 10 PSO and 5 CD, 318 participants.

**Protocol and integrity.** The method was unchanged: the MIX variant and abstention rule; the alarm cut-off $c = 1.542$ from the original development boundaries; and the comparators QNT, CBT and CAL-2, from the new development data. Material loss and harm used a $10^{-9}$ tolerance, and the primary set was all 15 cohorts pooled. The protocol, scoring code, cohort preparation records, library code, development data and models were frozen with SHA-256 fingerprints. Two rehearsals preceded scoring: the scorer reproduced all recorded E results for the original tasks exactly, and it ran end to end on the new tasks' development boundaries. Predictions were hashed before labels were read, and a safeguard refused any second scoring run.

**Result.** MIX met the decision rule fixed in advance on the primary set and on every pre-specified sensitivity set (Tables S11 and S12). Flagged subgroups: MIX recovered $R$ 1.00 in the FFPE cohort and in the cohort with surgical, cancer-adjacent controls. It recovered 0.40 in the paediatric rectal cohort GSE266325. It abstained in the paediatric rectal cohort GSE228122 (AUROC 0.61). The alarm flagged 4 of 6 material-loss cohorts, with 4 false alarms in 9.

**Post hoc summaries** (Table S13). These were added under a plan recorded beforehand, from the stored one-shot scores. They repeat for Stage 4 what Table S8 gives for Stage 3. The mean BA gain over all 15 cohorts is $+0.09$ [0.01, 0.17], and $+0.21$ [0.07, 0.35] over the six material-loss cohorts. Seven cohorts improved, eight were unchanged and none worsened. The interval for the pooled recovered fraction is wide (0.80 [0.36, 0.96]), because only six cohorts failed. Threshold placement accounts for a median 0.54 of the loss in the six material-loss cohorts (pooled 0.59), less than on D (0.78), E (0.61) and Stage 3 (0.80). With PCA it is 0.47 over nine material-loss cohorts. Per-cohort values are in Table S3. As a continuous score, the alarm statistic ranks

| Task | Role | Accession | Cases | Controls | Platform | Coverage | Notes |
| --- | --- | --- | ---: | ---: | --- | ---: | --- |
| PSO | development | GSE13355 | 58 | 64 | GPL570 | 1.000 | deposited batch- and sex-adjusted residuals |
| PSO | development | GSE201827 | 70 | 17 | GPL570 | 1.000 | |
| PSO | development | GSE212836 | 54 | 26 | GPL11154 | 1.000 | |
| CD | development | GSE126124 | 37 | 19 | GPL6244 | 1.000 | |
| CD | development | GSE166925 | 14 | 38 | GPL20301 | 1.000 | surgical; cancer-adjacent controls |
| CD | development | GSE221161 | 56 | 46 | GPL24676 | 1.000 | |
| CD | test | GSE36807 | 13 | 7 | GPL570 | 0.912 | cd activity uninflamed, screening colonoscopy controls |
| CD | test | GSE228122 | 6 | 15 | GPL24676 | 0.945 | paediatric, rectum only, cd activity uninflamed, non count normalisation, cases ileal cd rectum spared, partial transcript to gene mapping |
| CD | test | GSE230113 | 10 | 10 | GPL16791 | 0.934 | cd activity inflamed |
| CD | test | GSE261086 | 10 | 8 | GPL16791 | 0.955 | surgical tissue, surgical controls, cancer adjacent controls, cd activity mixed, non count normalisation, repeated biopsies per participant |
| CD | test | GSE266325 | 9 | 9 | GPL24676 | 1.000 | paediatric, rectum only, cd activity unknown |
| PSO | test | GSE14905 | 33 | 21 | GPL570 | 1.000 | |
| PSO | test | GSE47944 | 8 | 5 | GPL11154 | 0.951 | controls at minimum 5, surgical discard controls, s4 5 resolved from publication |
| PSO | test | GSE66511 | 12 | 12 | GPL16288 | 0.801 | |
| PSO | test | GSE74697 | 18 | 16 | GPL16791 | 0.921 | surgical discard controls, related centre group kept lowest accession, non count normalisation |
| PSO | test | GSE114286 | 18 | 9 | GPL17303 | 0.876 | includes paediatric participants |
| PSO | test | GSE142582 | 5 | 5 | GPL20301 | 0.856 | both classes at minimum 5, surgical discard controls, expected counts fractional |
| PSO | test | GSE205748 | 9 | 9 | GPL18573 | 1.000 | psoriatic arthritis plaques |
| PSO | test | GSE280414 | 9 | 5 | GPL11154 | 1.000 | ffpe, controls at minimum 5, control provenance partly ambiguous |
| PSO | test | GSE295540 | 7 | 6 | GPL16791 | 0.976 | expected counts fractional, control columns mapped by documented inference |
| PSO | test | GSE302831 | 8 | 6 | GPL34284 | 0.955 | control source unstated, lesional status inferred |

Table S10: Stage-4 sources (participants per class): the three development studies per new disease and the 15 test cohorts. Coverage = fraction of the task's frozen gene list mapped; it is 1 for the development studies by construction. Excluded candidates are described in the text.

material-loss cohorts above the others with AUROC 0.80 [0.52, 1.00]. The cut-off set on development data did not transfer (4 of 6 flagged; 4 of 9 false alarms), so the score carried over but its threshold did not.

**ComBat intervals in the main-text Stage-4 figure.** Added post hoc (Section S2). Each cohort's interval uses 2,000 class-stratified participant bootstraps that refit reference ComBat in every draw, as for the MIX intervals. In every cohort MIX improved, its interval stays at or above zero; ComBat's extends below zero in three of the cohorts it improved by at least 0.10 (GSE230113, GSE266325 and GSE36807). ComBat's two harms, GSE228122 ($-0.117$ [$-0.267$, 0.200]) and GSE302831 ($-0.062$ [$-0.188$, 0.000]), are in cohorts where MIX left BA unchanged.

**Biological provenance.** The Stage-4 preparation records note, cohort by cohort, ambiguous healthy controls, inferred lesion status, surgical or cancer-adjacent controls, differences in tissue and disease activity, paediatric participants, formalin-fixed (FFPE) tissue, deposited non-count values and repeated biopsies. GSE280414 excluded four ambiguous controls before any result was known; the origin of some remaining controls is still uncertain. The healthy-control samples of GSE295540 and the lesion status of GSE302831 were inferred from the study records. GSE228122 (spared rectum in ileal Crohn's disease) and the uninflamed or unknown-activity cohorts compare different biological states from the other cohorts. Repeated biopsies are averaged per participant.

After scoring, we removed flagged cohorts by their metadata, with every model and decision unchanged (Table S14). Without the three cohorts with ambiguous or inferred labels, the MIX gain is 0.098 [0.023, 0.189] over twelve cohorts; without the surgical-control cohorts it is 0.050 [0.017, 0.086] over eleven. Removing all ten flagged cohorts leaves five (four PSO, one CD)

| Cohort | Task | n | AUROC | BA* | Fixed | MIX | MIX−fixed 95% CI | CBT | QNT | CAL-2 | MIX action | Alarm |
|---|---|---|---|---|---|---|---|---|---|---|---|---|
| GSE114286 | PSO | 27 | 1.000 | 1.000 | 1.000 | 1.000 | [0.000, 0.000] | 1.000 | 0.972 | 0.500 | acted | no |
| GSE142582 | PSO | 10 | 1.000 | 1.000 | 1.000 | 1.000 | [0.000, 0.000] | 1.000 | 0.900 | 0.500 | acted | no |
| GSE14905 | PSO | 54 | 0.997 | 0.976 | 0.952 | 0.946 | [-0.050, 0.080] | 0.970 | 0.976 | 0.500 | acted | yes |
| GSE205748 | PSO | 18 | 1.000 | 1.000 | 1.000 | 1.000 | [0.000, 0.000] | 1.000 | 0.889 | 0.611 | acted | yes |
| GSE280414 | PSO | 14 | 1.000 | 1.000 | 0.900 | 1.000 | [0.000, 0.300] | 1.000 | 1.000 | 0.700 | acted | no |
| GSE295540 | PSO | 13 | 1.000 | 1.000 | 0.917 | 1.000 | [0.000, 0.250] | 1.000 | 0.917 | 0.500 | acted | yes |
| GSE302831 | PSO | 14 | 1.000 | 1.000 | 1.000 | 1.000 | [-0.250, 0.000] | 0.938 | 0.917 | 0.500 | acted | no |
| GSE47944 | PSO | 13 | 1.000 | 1.000 | 1.000 | 1.000 | [0.000, 0.000] | 1.000 | 1.000 | 0.800 | acted | yes |
| GSE66511 | PSO | 24 | 1.000 | 1.000 | 1.000 | 1.000 | [0.000, 0.000] | 1.000 | 0.875 | 0.500 | acted | no |
| GSE74697 | PSO | 34 | 1.000 | 1.000 | 0.500 | 0.972 | [0.417, 0.500] | 0.972 | 0.906 | 0.500 | acted | yes |
| GSE228122 | CD | 21 | 0.611 | 0.667 | 0.583 | 0.583 | [-0.200, 0.167] | 0.467 | 0.600 | 0.500 | abstained | no |
| GSE230113 | CD | 20 | 1.000 | 1.000 | 0.850 | 0.950 | [0.000, 0.250] | 0.950 | 1.000 | 0.700 | acted | no |
| GSE261086 | CD | 18 | 0.950 | 0.887 | 0.550 | 0.887 | [0.000, 0.500] | 0.787 | 0.838 | 0.887 | acted | yes |
| GSE266325 | CD | 18 | 0.914 | 0.889 | 0.611 | 0.722 | [0.000, 0.278] | 0.722 | 0.889 | 0.833 | acted | yes |
| GSE36807 | CD | 20 | 0.736 | 0.769 | 0.538 | 0.698 | [0.000, 0.385] | 0.698 | 0.665 | 0.500 | acted | yes |

Table S11: Stage-4 one-shot results per cohort (frozen protocol; new diseases). BA* is the in-sample best-threshold oracle; the interval refits MIX in every bootstrap draw (2,000 draws).

| Set | Cohorts | Material-loss | Median R | Harms / allowance | Confirmed |
|---|---|---|---|---|---|
| Primary (all 15) | 15 | 6 | 0.817 | 0/1 | yes |
| Crohn's only | 5 | 4 | 0.679 | 0/1 | yes |
| Psoriasis only | 10 | 2 | 0.972 | 0/1 | yes |
| $\geq 16$ participants | 10 | 5 | 0.690 | 0/1 | yes |
| $< 16$ participants | 5 | 1 | 1.000 | 0/1 | yes |
| Without TPM/FPKM/RPKM | 12 | 4 | 0.679 | 0/1 | yes |
| One per related centre | 15 | 6 | 0.817 | 0/1 | yes |
| Crohn's, active/inflamed only | 2 | 2 | 0.833 | 0/1 | yes |
| PCA representation | 15 | 9 | 0.929 | 0/1 | yes |

Table S12: Pre-specified Stage-4 decision quantities on the primary set and every pre-specified sensitivity set (material loss iff $\text{BA*} - \text{BA}_{\text{fixed}} \geq 0.10 - 10^{-9}$; harm iff $\text{BA}_{\text{fixed}} - \text{BA}_{\text{MIX}} > 0.05 + 10^{-9}$).

| Summary | Estimate | 95% interval |
|---|---|---|
| Mean $\Delta$BA, all 15 (hierarchical bootstrap) | 0.090 | [0.012, 0.167] |
| Mean $\Delta$BA, 6 material-loss | 0.213 | [0.068, 0.349] |
| Improved / unchanged / worsened (sign test p=0.016) | 7/8/0 | |
| Median R, material-loss (pre-specified statistic) | 0.817 | [0.533, 1.000] |
| Mean R, material-loss | 0.784 | [0.593, 0.939] |
| Pooled R, material-loss | 0.802 | [0.358, 0.960] |
| Alarm statistic as a score, AUROC for material loss, Stage 4 | 0.796 | [0.519, 1.000] |
| Alarm AUROC, all 42 cohorts outside development | 0.795 | [0.644, 0.925] |
| Threshold-placement share of the loss, P-EXP (6 material-loss): median / pooled | 0.536 / 0.594 | |
| Threshold-placement share of the loss, P-PCA (9 material-loss): median / pooled | 0.469 / 0.498 | |

Table S13: Post hoc Stage-4 summaries, computed from the stored one-shot scores as for Stage 3 (Table S8). $\Delta$BA: MIX minus the fixed threshold. The hierarchical bootstrap resamples cohorts, then participants, and refits MIX in every draw (10,000 replicates). Improved and worsened: a change of more than 0.02. The alarm rows use the alarm statistic as a continuous score; at the development cut-off it flagged 4 of 6 material-loss Stage-4 cohorts and 4 of the 9 others.

that the fixed threshold already classified almost perfectly (BA 0.960), and MIX kept that accuracy (gain 0.019 [$-0.004$, 0.060]). The full 15-cohort evaluation remains the primary result.

| Set | Method | $N$ | Fixed | BA | Gain [95% CI] |
|---|---|---|---|---|---|
| All frozen cohorts | MIX | 15 | 0.827 | 0.917 | 0.090 [0.030, 0.168] |
| All frozen cohorts | ComBat | 15 | 0.827 | 0.900 | 0.073 [0.011, 0.149] |
| Exclude ambiguous/inferred | MIX | 12 | 0.799 | 0.897 | 0.098 [0.023, 0.189] |
| Exclude ambiguous/inferred | ComBat | 12 | 0.799 | 0.881 | 0.082 [0.007, 0.171] |
| Exclude surgical controls | MIX | 11 | 0.850 | 0.900 | 0.050 [0.017, 0.086] |
| Exclude surgical controls | ComBat | 11 | 0.850 | 0.886 | 0.036 [-0.011, 0.082] |
| Exclude activity/tissue flags | MIX | 12 | 0.889 | 0.980 | 0.091 [0.016, 0.182] |
| Exclude activity/tissue flags | ComBat | 12 | 0.889 | 0.968 | 0.079 [0.011, 0.167] |
| Exclude union of flags | MIX | 5 | 0.960 | 0.979 | 0.019 [-0.004, 0.060] |
| Exclude union of flags | ComBat | 5 | 0.960 | 0.984 | 0.023 [0.000, 0.063] |

Table S14: Stage-4 results after removing cohorts flagged for their sample provenance (post hoc; saved whole-cohort decisions, unchanged). Cohorts were selected from their metadata alone. Intervals resample cohorts with the fitted decisions held fixed. Ambiguous or inferred labels: GSE280414, GSE295540 and GSE302831; surgical controls: GSE47944, GSE74697, GSE142582 and GSE261086; activity or tissue: GSE36807, GSE228122 and GSE266325. Removing all ten leaves five cohorts that the fixed threshold already classified almost perfectly.

## S9 Stage 5: a new tissue

Stage 5 applies the Stage-4 Crohn's-disease classifier, trained on colon tissue, unchanged to the six eligible ileum cohorts (436 participants). Table S15 gives the decision details for both model types, and Table S16 every comparator of main-text Table 2 on these cohorts (post hoc); the split of the lost accuracy is in Table S4, and Table S17 gives every eligibility decision. The exact sign-flip $p$-values for BG14 versus MIX in Stage 5 are 0.656 (linear) and 0.563 (TabPFN). With TabPFN, MIX also raises the equal-class log loss, from 0.665 to 0.770. On a separate held-out panel of four of these cohorts, with thresholds fitted on 16 unlabelled reference participants (100 splits per cohort), neither TabPFN repair-gain interval excludes zero.

| Stage 5, 6 cohorts / 436 people | Linear | TabPFN[†] |
|---|---|---|
| Material-loss cohorts | 5 / 6 | 4 / 6 |
| Median $R$, MIX / BG14 | 0.66 / 0.63 | 0.23 / 0.42 |
| $R \geq 0.50$ criterion, MIX / BG14 | Met / met | Not met / not met |
| MIX abstentions | 1 / 6 | 2 / 6 |
| Any BA decrease, MIX / BG14 | 0 / 0 | 0 / 0 |
| Exact $p$, MIX versus fixed | 0.12500 | 0.25000 |
| Exact $p$, BG14 versus fixed | 0.03125 | 0.12500 |
| Median threshold-placement share | 0.42 | 0.44 |

Table S15: Stage-5 decision details for both model types (main-text Table 1 gives the decision rule for all frozen stages). Cohorts, not participants, are the units of analysis; exact two-sided sign-flip tests are unadjusted. Linear AUROC is 0.67 and 0.75 in two cohorts, where part of the loss is ranking rather than threshold placement. BG14 minus MIX is +0.014 [$-0.039$, 0.066] (linear) and +0.032 [$-0.060$, 0.126] (TabPFN). With TabPFN, BG14 improves decisions but not equal-class Brier/log loss (0.225/0.665 fixed; 0.236/1.481 BG14). Cohort details (control types, tissue state, formalin-fixed archival tissue, submission batches and the two small cohorts, $n = 11$ and 14) are given in this section. [†]Additional analysis.

## S10 Comparable repair: further comparators

Table S18 gives the comparators of main-text Table 2 on Stages 3 and 4, and Table S16 on Stage 5. Rank normalisation, ZCR and prior adjustment were in neither frozen protocol; they were added after the labels of these cohorts were known, under plans recorded beforehand, so that every comparator has a value on every cohort set.

**Pipelines.** Rank normalisation replaces each sample's expression values by within-sample average-rank percentiles over the task's gene list, followed by training-only imputation, standardisation and the same class-balanced classifier. It differs from the procedure of Zheng and Chen (2026) in our task gene lists, imputation of unmapped genes after ranking, our regularisation and class weighting, participant-level aggregation and pooled training on several studies. ZCR uses the same classifier with robust scaling, each unlabelled target batch being scaled by its own per-gene median and IQR. Prior adjustment re-estimates the target case fraction from the stored scores by expectation-maximisation.

| Cohort | Fixed | Dev. Platt | QNT | ZCR | ComBat | MIX | BG14 | EM | Rank |
| --- | --- | --- | --- | --- | --- | --- | --- | --- | --- |
| E-MTAB-5790 | 0.500 | 0.500 | 0.632 | 0.580 | 0.639 | 0.665 | 0.615 | 0.500 | 0.500 |
| E-MTAB-6593 | 0.500 | 0.500 | 0.646 | 0.562 | 0.562 | 0.500 | 0.625 | 0.500 | 0.625 |
| GSE186582 | 0.625 | 0.500 | 0.766 | 0.721 | 0.690 | 0.756 | 0.789 | 0.515 | 0.696 |
| GSE199906* | 0.809 | 0.500 | 0.777 | 0.487 | 0.761 | 0.809 | 0.849 | 0.809 | 0.738 |
| GSE215924 | 0.500 | 0.571 | 0.786 | 0.807 | 0.771 | 0.757 | 0.779 | 0.500 | 0.500 |
| GSE68570 | 0.500 | 0.500 | 0.817 | 0.733 | 0.833 | 0.833 | 0.750 | 0.500 | 0.717 |
| Mean | 0.572 | 0.512 | 0.737 | 0.648 | 0.710 | 0.720 | 0.734 | 0.554 | 0.629 |
| Pooled $R$ | – | $-0.04$ | 0.69 | 0.53 | 0.59 | 0.60 | 0.63 | $-0.07$ | 0.28 |

Table S16: Every comparator of main-text Table 2 on the six Stage-5 cohorts: balanced accuracy of the linear Crohn's-disease colon classifier, applied unchanged to whole unlabelled cohorts (post hoc; MIX and BG14 as in the frozen evaluation). *The cohort without material loss, on which harm is assessed. Pooled $R$ over the five material-loss cohorts. Labels were read only after the Stage-5 decisions were hashed. Reference ComBat adjusts ileum expression towards the colon development data.

| Stage-5 cohort | CD | Control | AUROC linear / TabPFN | Recorded applicability concerns |
| --- | --- | --- | --- | --- |
| GSE68570 | 6 | 5 | 0.900 / 0.750 | cd activity unknown; control provenance unstated; both classes near minimum; related centre GSE83448; cross tissue ileum |
| GSE83448 | 19 | 14 | – | cd activity inflamed; surgical tissue; surgical controls; submitter probe filter; related centre GSE68570; cross tissue ileum |
| GSE186582 | 196 | 25 | 0.899 / 0.927 | cd activity inflamed; surgical tissue; surgical controls; cancer adjacent controls; submitter probe filter; cross tissue ileum |
| GSE199906 | 18 | 25 | 0.900 / 0.980 | cd activity unknown; treatment naive; batch suffix linked to class; two submission batches; cross tissue ileum; non count normalisation |
| GSE215924 | 70 | 9 | 0.954 / 0.859 | cd activity unknown; surgical tissue; cancer adjacent controls; cross tissue ileum; non count normalisation |
| E-MTAB-5790 | 36 | 32 | 0.670 / 0.804 | ffpe archival; technical replicates; cd activity unknown; cross tissue ileum |
| E-MTAB-6593 | 8 | 6 | 0.750 / 0.792 | cd activity mixed; non normalised intensity; controls at minimum region; cross tissue ileum |

Table S17: All seven Stage-5 eligibility decisions. GSE83448 was excluded for gene coverage 0.758, below the 0.80 minimum, and was not scored. GSE215924: the original publication describes uninflamed tissue, and its activity-unknown flag is kept. Among material-loss cohorts, threshold placement accounts for a median 0.42 of the lost BA with the linear model and 0.44 with TabPFN; the rest comes from overlapping case and control scores.

**Results.** On Stage 3, rank normalisation reached mean BA 0.753 and ZCR 0.864, against 0.683 for the fixed threshold and 0.882 for MIX. On Stage 4 they reached 0.645 and 0.857, against 0.827 and 0.917, with seven and five harms among nine cohorts, and prior adjustment reached 0.810. Rank normalisation left the ranking almost unchanged (mean AUROC 0.941 against 0.946 on Stage 3), and MIX fitted on its scores recovered the loss (0.886 and 0.906), so its failure is one of threshold placement. ZCR lowered mean AUROC (0.928 and 0.909 against 0.946 and 0.947).

**Psoriasis without the residual-valued study.** One psoriasis development study (GSE13355, 122 of 289 samples) is deposited as per-probe-centred residuals, so its within-sample ranks are ranks of residuals, and psoriasis accounts for most of rank normalisation's Stage-4 drop (0.927 to 0.661, against 0.627 to 0.612 for Crohn's disease). Refitting both psoriasis models without it (Table S19) raises rank normalisation from 0.661 to 0.832 on the ten psoriasis cohorts, still below the fixed threshold (0.927), while ZCR does not improve (0.933 to 0.882). The comparators' Stage-4 harms are therefore not caused by that study alone.

**ComBat.** MIX minus ComBat in mean BA is $-0.006$ $[-0.040, 0.025]$ on Stage 3, 0.017 $[-0.002, 0.039]$ on Stage 4 and 0.010 $[-0.025, 0.043]$ on Stage 5 (10,000 paired cohort resamples of the saved full-cohort decisions).

# S11 Held-out reference batches (post hoc)

The protocol was recorded before computation, after the original outcomes were known; it uses only frozen participant scores and the unchanged MIX implementation. For each cohort, 100 label-blind uniform permutations select $r$ unlabelled reference participants ($r = 8$, 16, 24 or 32). MIX is fitted on their scores, and the threshold is applied to the remaining participants,

| Stage | Method | Cohorts | Mean BA | Pooled R | Harms | One-class | Mean AUROC |
|---|---|---|---|---|---|---|---|
| 3 | Fixed threshold (record) | 22 | 0.683 | – | – | 10 | 0.946 |
| 3 | MIX (record) | 22 | 0.882 | 0.793 | 1/7 | 2 | 0.946 |
| 3 | CBT (record) | 22 | 0.888 | 0.802 | 0/7 | 0 | 0.946 |
| 3 | ZCR | 22 | 0.864 | 0.732 | 1/7 | 0 | 0.928 |
| 3 | Rank, fixed threshold | 22 | 0.753 | 0.416 | 2/7 | 7 | 0.941 |
| 3 | Rank, MIX on the rank scores | 22 | 0.886 | 0.804 | 1/7 | 0 | 0.941 |
| 4 | Fixed threshold (record) | 15 | 0.827 | – | – | 1 | 0.947 |
| 4 | MIX (record) | 15 | 0.917 | 0.802 | 0/9 | 0 | 0.947 |
| 4 | CBT (record) | 15 | 0.900 | 0.739 | 2/9 | 0 | 0.937 |
| 4 | ZCR | 15 | 0.857 | 0.699 | 5/9 | 0 | 0.909 |
| 4 | EM prior adjustment, $\pi_s = 0.5$ | 15 | 0.810 | −0.090 | 1/9 | 4 | 0.947 |
| 4 | EM prior adjustment, $\pi_s = \pi_{\text{train}}$ | 15 | 0.817 | −0.090 | 1/9 | 4 | 0.947 |
| 4 | Rank, fixed threshold | 15 | 0.645 | −0.243 | 7/9 | 7 | 0.945 |
| 4 | Rank, MIX on the rank scores | 15 | 0.906 | 0.812 | 2/9 | 0 | 0.945 |

Table S18: Post hoc comparators on the 22 Stage-3 and 15 Stage-4 cohorts, beside the frozen record (fixed threshold, MIX and CBT; P-EXP). ZCR: a robust-scaling model fitted on development data, with each unlabelled target batch scaled by its own per-gene median and IQR, at the fixed threshold. EM: label-shift prior adjustment of the stored Stage-4 scores (source prior 0.5, or the training case fraction), thresholding the adjusted posterior at 0.5; its Stage-3 and E values are in main-text Table 2. Rank: per-sample rank normalisation (P-RANK), at the fixed threshold or with MIX fitted on its scores. Pooled R $= \sum(\text{BA} - \text{BA}_{\text{fixed}}) / \sum(\text{BA}^* - \text{BA}_{\text{fixed}})$ over the record's material-loss cohorts (15 in Stage 3, 6 in Stage 4), with $\text{BA}_{\text{fixed}}$ and $\text{BA}^*$ from P-EXP. Harms: non-material cohorts losing more than 0.05 BA against the P-EXP fixed threshold; the Stage-3 ZCR count leaves out GSE13367, which loses exactly 0.050 (a comparison without tolerance gives 2/7). One-class: cohorts assigned entirely to one class. Mean equal-class Brier score, Stage 3/Stage 4: fixed 0.285/0.149, MIX 0.103/0.076, CBT 0.087/0.086, rank 0.224/0.286, rank with MIX 0.095/0.081. Mean BA differences with 95% hierarchical-bootstrap intervals (10,000 replicates; cohorts, then participants; ZCR rescaled and MIX refitted in every draw): Stage 3, ZCR − fixed +0.181 [0.082, 0.267], ZCR − MIX −0.018 [−0.092, 0.021], rank − fixed +0.070 [−0.036, 0.176], rank − MIX −0.129 [−0.224, −0.050]; Stage 4, ZCR − fixed +0.031 [−0.072, 0.123], ZCR − MIX −0.060 [−0.123, 0.002], rank − fixed −0.182 [−0.294, −0.077], rank − MIX −0.272 [−0.364, −0.166]. The labels of these cohorts were known; none of these comparators was in the Stage-4 protocol, and neither ZCR nor rank normalisation was in the Stage-3 protocol.

| Method | Fitted on | Mean BA | Harms | One-class | AUROC | BA (15) | Harms (15) |
|---|---|---|---|---|---|---|---|
| Fixed threshold (record) | all three | 0.927 | – | 1 | 1.000 | 0.827 | – |
| Rank, fixed threshold | all three | 0.661 | 6/8 | 5 | 0.999 | 0.645 | 7/9 |
| Rank, fixed threshold | two studies | 0.832 | 4/8 | 1 | 1.000 | 0.759 | 5/9 |
| Rank, MIX on the rank scores | all three | 0.977 | 1/8 | 0 | 0.999 | 0.906 | 2/9 |
| Rank, MIX on the rank scores | two studies | 0.980 | 1/8 | 0 | 1.000 | 0.909 | 2/9 |
| ZCR | all three | 0.933 | 4/8 | 0 | 0.993 | 0.857 | 5/9 |
| ZCR | two studies | 0.882 | 5/8 | 0 | 0.991 | 0.823 | 6/9 |

Table S19: Post hoc: the psoriasis rank-normalisation and ZCR models fitted on all three development studies, or on the two that remain without GSE13355 (deposited as residuals), on the 10 psoriasis Stage-4 cohorts. Mean BA, harms, one-class and mean AUROC refer to these cohorts. Harms: non-material psoriasis cohorts losing more than 0.05 BA against the record's fixed threshold. One-class: cohorts assigned entirely to one class. BA (15) and Harms (15): the Stage-4 totals over all 15 cohorts, with the Crohn's cohorts as before. Mean BA difference, without minus with the study, with a cohort-resampling 95% interval (10,000 replicates): rank normalisation +0.171 [0.029, 0.311]; MIX on the rank scores +0.004 [0.000, 0.009]; ZCR −0.051 [−0.115, 0.000]. Rank normalisation without the study against the record's fixed threshold: −0.095 [−0.193, −0.013]. The primary model was not refitted.

of whom at least eight are required. Of 37 cohorts, 28, 18, 12 and 9 were eligible at these sizes. Split results are averaged within cohort before 10,000-draw cohort resampling; splits are not independent units, and the 15 splits whose evaluation subset contains one class are kept with BA unavailable.

At 16 references (18 cohorts; main-text Table 3), mean held-out BA rose from 0.723 to 0.864, close to the 0.892 that MIX reached when fitted on the whole cohort; MIX abstained in 15.6% of splits, and 4.6% of evaluable splits lost more than 0.05 BA. The four Stage-4 cohorts showed a similar gain ($+0.115$ $[-0.008, 0.354]$). On the nine cohorts eligible at every size, the mean gain rose from 0.025 with eight references to 0.118 with 32, while abstention fell from 67.7% to 2.4% (Figure S2). Equal-class log loss fell with 16 references (1.552 to 1.187) but not with eight (1.470 to 1.525).

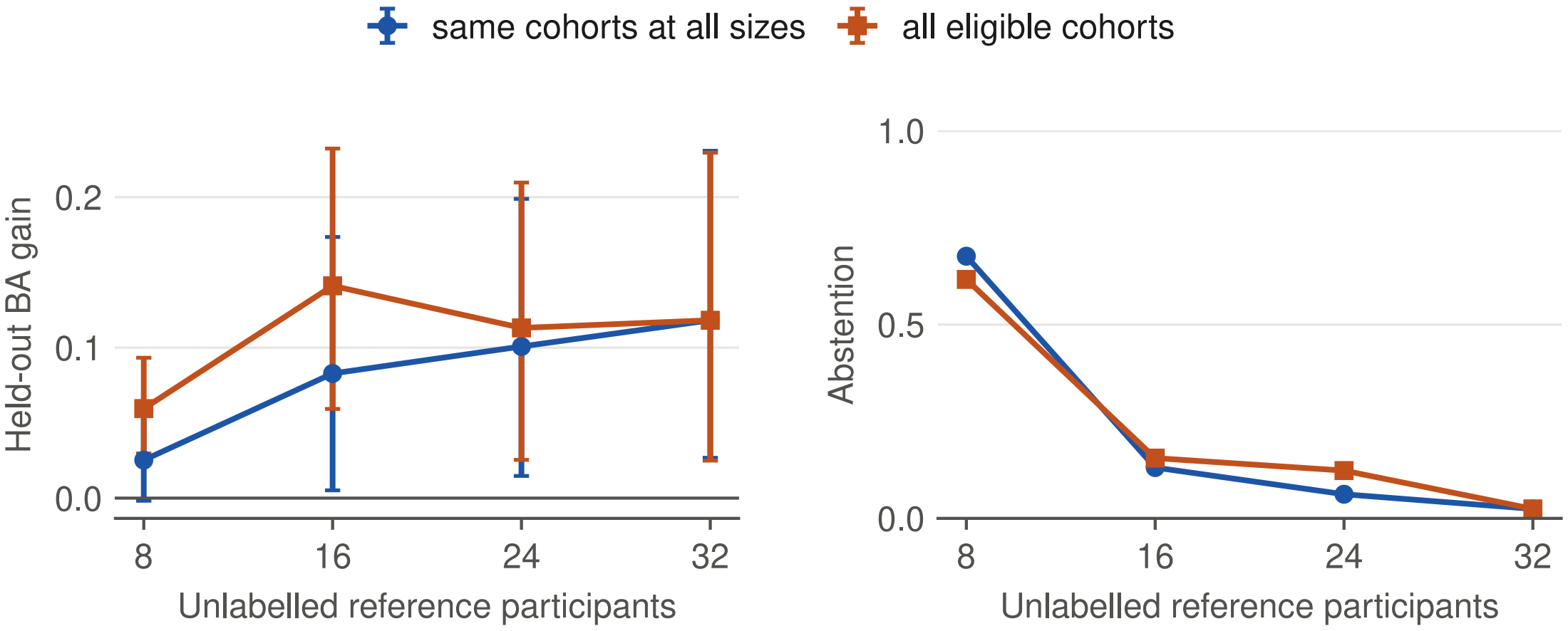


Figure S2: Held-out reference batches. MIX is fitted on unlabelled reference participants and applied to different participants of the same cohort; gains are over the fixed threshold on the same evaluation participants, averaged within cohorts before pooling. Bars resample cohorts. The common-cohort curve uses nine cohorts at every size; the all-eligible curve changes cohort composition.

## S12 Label budgets (post hoc)

**Design.** The protocol and implementation were recorded before new fits, and development-selected parameters before target scoring; target outcomes were already known, although fitting never uses evaluation outcomes. The primary panel reuses the 16-reference permutations of Section S11: 18 cohorts with at least 24 participants (4 AD, 10 UC, 4 PSO) and budgets of 0, 2, 4, 8 and 16 random labels. A secondary panel of nine cohorts with at least 40 participants (1 AD, 7 UC, 1 PSO) reserves 32 reference participants and tests up to 32 labels. Neither panel includes a Crohn's-disease cohort. Each cohort has 100 predetermined uniform permutations; the first $b$ reference participants supply labels at budget $b$, so acquisition is nested, and supervised methods see only those $b$ scores and labels. BG14 and MIX fit the first 16 unlabelled scores, and every method is evaluated on the same remaining participants.

**Supervised methods.** Regularised intercept updating, regularised Platt scaling, the empirical-Bayes offset and label-derived threshold selection, which maximises labelled-subset BA. Class-balanced likelihoods are primary. One-class labelled subsets fall back to a regularised intercept fit. Regularisation strengths were selected on ten development boundaries only ($\tau = 16$; $C = 1$ for Platt scaling), not per target cohort.

**Uncertainty and crossover.** Repeat means are averaged within cohort and then over cohorts; 10,000 shared cohort-bootstrap draws keep methods and budgets paired. A crossover is the first tested budget at which a method's mean BA reaches BG14; draws that never cross are counted, not extrapolated, and intervals are pointwise.

**Results** (Tables S20 and S21). With 16 unlabelled scores, BG14 reaches mean held-out BA 0.900 on the primary panel. Regularised Platt scaling is below it with four labels ($-0.032$ $[-0.048, -0.016]$), first reaches it with eight ($+0.003$ $[-0.009, 0.021]$) and is $+0.015$ $[0.000, 0.040]$ with sixteen; 2.4% of bootstrap draws do not reach BG14 by sixteen labels. Intercept and empirical-Bayes updates first reach BG14 with eight labels and threshold selection with sixteen, with 22.8%, 11.6% and 37.8% of draws not reaching it. By median or size-weighted cohort BA, Platt's crossover moves to sixteen labels. On the secondary panel, BG14's mean is 0.890 and Platt scaling crosses at eight labels (bootstrap range 8 to 16). Against MIX (0.864), the supervised methods cross at four labels.

## S13 Comparison with BG14 (post hoc)

**Design.** A separate protocol and its tested implementation were recorded before any new fit, after earlier outcomes were known. BG14 is the observed-likelihood plug-in rule of Brümmer and Garcia-Romero (2014): two Gaussian components with one

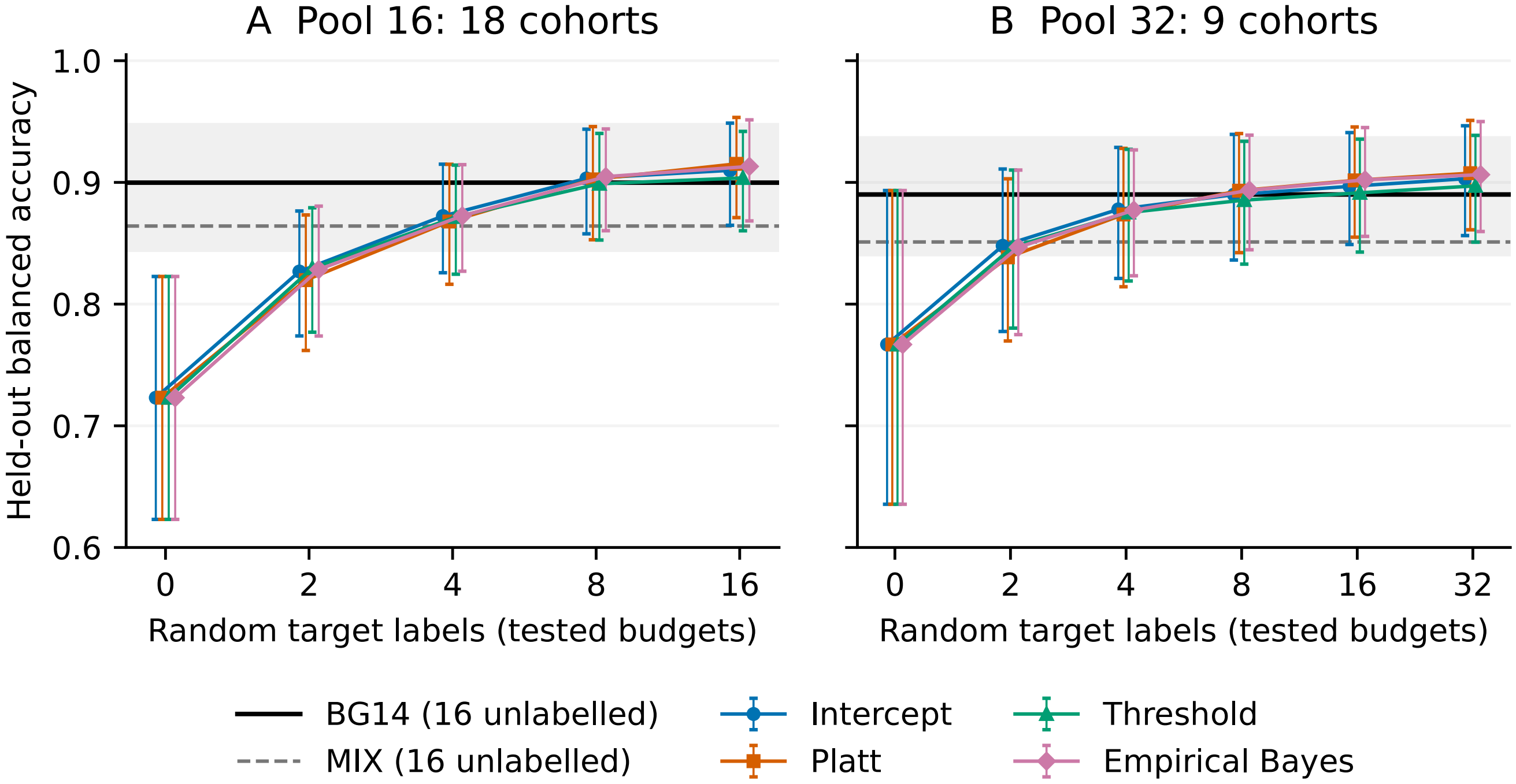


Figure S3: Matched label budgets (post hoc). The 18-cohort, 16-person reference panel and the nine-cohort, 32-person panel are separate populations; their curves are not spliced. BG14 and MIX use 16 unlabelled scores; supervised methods use only their labelled prefix. Methods share held-out participants within each panel. Repeats are averaged within cohorts before equal-cohort pooling; intervals resample cohorts. Shading shows BG14’s interval. Lines connect tested budgets only. Crossings are descriptive, not equivalence or universal label requirements; paired differences and harms appear in Tables S20 and S21.

| Method | Labels | BA | $\Delta$BA [95% CI] | $\Delta$harm pp [95% CI] |
| --- | --- | --- | --- | --- |
| All supervised | 0 | 0.723 | -0.177 [-0.277, -0.084] | -7.389 [-15.778, -1.000] |
| Intercept | 2 | 0.827 | -0.073 [-0.109, -0.039] | 4.278 [-3.889, 13.389] |
| Intercept | 4 | 0.872 | -0.027 [-0.045, -0.010] | 1.833 [-2.056, 5.389] |
| Intercept | 8 | 0.903 | 0.003 [-0.012, 0.025] | -1.056 [-4.778, 2.167] |
| Intercept | 16 | 0.910 | 0.010 [-0.008, 0.037] | -2.389 [-7.222, 1.335] |
| Platt | 2 | 0.820 | -0.080 [-0.115, -0.048] | 6.788 [-0.501, 15.289] |
| Platt | 4 | 0.868 | -0.032 [-0.048, -0.016] | 4.561 [1.338, 7.950] |
| Platt | 8 | 0.902 | 0.003 [-0.009, 0.021] | 0.448 [-2.108, 2.948] |
| Platt | 16 | 0.915 | 0.015 [0.000, 0.040] | -2.722 [-6.667, 0.222] |
| Threshold | 2 | 0.830 | -0.070 [-0.105, -0.037] | 5.333 [-1.889, 13.946] |
| Threshold | 4 | 0.872 | -0.028 [-0.044, -0.012] | 3.778 [0.167, 7.556] |
| Threshold | 8 | 0.899 | -0.001 [-0.015, 0.018] | -0.111 [-4.944, 4.446] |
| Threshold | 16 | 0.904 | 0.004 [-0.013, 0.026] | -2.611 [-8.167, 2.000] |
| Empirical Bayes | 2 | 0.828 | -0.071 [-0.111, -0.035] | -0.444 [-8.278, 6.722] |
| Empirical Bayes | 4 | 0.873 | -0.027 [-0.048, -0.006] | -0.833 [-5.167, 2.611] |
| Empirical Bayes | 8 | 0.905 | 0.005 [-0.010, 0.026] | -2.667 [-7.333, 0.833] |
| Empirical Bayes | 16 | 0.913 | 0.013 [-0.004, 0.040] | -2.889 [-8.000, 0.889] |

Table S20: Exploratory matched BG14 comparison, pool 16 (18 cohorts). BG14 uses 16 unlabelled scores, BA 0.900 [0.844, 0.947]. Each supervised method uses only its labelled prefix; zero labels gives frozen decisions. Differences are supervised minus BG14. Harm differences are percentage points of split losses greater than 0.05 versus frozen, not the original non-material endpoint. Intervals resample whole cohorts after averaging repeats, paired across methods. Three one-class evaluation splits in one primary cohort have unavailable BA and are excluded identically within each cohort; no cohort is dropped. Intervals are pointwise, without multiplicity adjustment.

| Method | Labels | BA | ΔBA [95% CI] | Δharm pp [95% CI] |
| --- | --- | --- | --- | --- |
| All supervised | 0 | 0.767 | -0.123 [-0.251, -0.007] | -16.444 [-32.444, -3.111] |
| Intercept | 2 | 0.848 | -0.042 [-0.079, -0.007] | -1.556 [-9.444, 4.778] |
| Intercept | 4 | 0.878 | -0.012 [-0.024, 0.001] | -2.111 [-7.444, 2.778] |
| Intercept | 8 | 0.890 | -0.00016 [-0.011, 0.010] | -4.000 [-10.000, 0.444] |
| Intercept | 16 | 0.897 | 0.007 [-0.004, 0.017] | -5.333 [-13.447, 0.778] |
| Intercept | 32 | 0.903 | 0.013 [0.003, 0.024] | -5.667 [-14.000, 0.667] |
| Platt | 2 | 0.838 | -0.052 [-0.085, -0.021] | 2.778 [-2.556, 8.444] |
| Platt | 4 | 0.874 | -0.016 [-0.032, -0.005] | 0.778 [-3.111, 4.667] |
| Platt | 8 | 0.893 | 0.003 [-0.005, 0.011] | -2.444 [-7.111, 1.111] |
| Platt | 16 | 0.902 | 0.012 [0.005, 0.019] | -5.000 [-11.003, -0.444] |
| Platt | 32 | 0.908 | 0.017 [0.009, 0.026] | -5.556 [-13.111, 0.222] |
| Threshold | 2 | 0.847 | -0.043 [-0.076, -0.013] | 1.667 [-3.333, 7.000] |
| Threshold | 4 | 0.875 | -0.015 [-0.024, -0.005] | 0.111 [-5.556, 5.778] |
| Threshold | 8 | 0.885 | -0.005 [-0.015, 0.006] | -3.111 [-10.889, 2.778] |
| Threshold | 16 | 0.891 | 0.001 [-0.012, 0.015] | -4.333 [-13.556, 2.556] |
| Threshold | 32 | 0.897 | 0.007 [-0.007, 0.021] | -5.556 [-15.556, 2.111] |
| Empirical Bayes | 2 | 0.847 | -0.043 [-0.086, -0.003] | -7.222 [-17.222, -0.556] |
| Empirical Bayes | 4 | 0.877 | -0.013 [-0.030, 0.007] | -6.778 [-16.667, 0.889] |
| Empirical Bayes | 8 | 0.894 | 0.004 [-0.007, 0.014] | -5.111 [-13.000, 1.111] |
| Empirical Bayes | 16 | 0.902 | 0.012 [0.002, 0.022] | -5.778 [-13.889, 0.333] |
| Empirical Bayes | 32 | 0.906 | 0.016 [0.006, 0.026] | -5.889 [-14.222, 0.333] |

Table S21: Exploratory matched BG14 comparison, pool 32 (9 cohorts). BG14 uses 16 unlabelled scores, BA 0.890 [0.841, 0.937]. Each supervised method uses only its labelled prefix; zero labels gives frozen decisions. Differences are supervised minus BG14. Harm differences are percentage points of split losses greater than 0.05 versus frozen, not the original non-material endpoint. Intervals resample whole cohorts after averaging repeats, paired across methods. Three one-class evaluation splits in one primary cohort have unavailable BA and are excluded identically within each cohort; no cohort is dropped. Intervals are pointwise, without multiplicity adjustment.

shared variance and a free mixture proportion, fitted by expectation-maximisation with ten initialisations, and a threshold at the midpoint of the two means, which is where the log likelihood ratio crosses zero under equal deployment priors and costs. No source predictions or target labels enter fitting, and all 4,600 fits converged. The primary panel reuses the 18 cohorts, 16 references, permutations and fitting seeds of Section S11; a secondary panel uses eight references.

**Results** (Tables S22, S23 and S24). BG14 reaches held-out BA 0.900 against 0.864 for MIX, a paired advantage of 0.036 [0.010, 0.074]. Fourteen cohort means favour BG14, two favour MIX and two tie, and every single-cohort deletion leaves a positive mean advantage (0.020 to 0.040). BG14 also has lower threshold and split variability and better equal-class log loss (0.544 against 1.187), but harms slightly more splits (7.4% against 4.6%; worst loss 0.406 against 0.321). With eight references, BG14 reaches 0.892 against 0.786 for MIX, which abstains in 61.6% of splits.

**Ablations.** Removing MIX's gate raises BA to 0.876 but harms to 8.1%. Replacing MIX's unequal-variance crossing with the gated midpoint gives 0.878 with 3.5% harm, so the more elaborate crossing shows no advantage here.

**Methods not run.** Unsupervised prediction alignment (UPA) needs reference predictions from the same deployed model and a source operating point (Roschewitz et al. 2023); the saved predictions here come from different models, so UPA was not run.

## S14 A second model type: TabPFN

This section gives the TabPFN results on the development and external cohorts; the Stage-5 results are in Section S9. On the five earlier external cohorts, TabPFN reaches mean BA 0.927 with BG14 (MIX 0.941; fixed 0.838; main-text Figure 2). Table S25 gives the exact whole-cohort values behind that figure for both model types.

**Development and earlier external splits.** The pinned TabPFN v2 checkpoint (Hollmann et al. 2025), with training-median imputation, 500 training-selected genes and eight estimators, exhibited material loss at 5 of 14 D/E boundaries. MIX improved four of those five; on an external AD cohort, AUROC was 0.929 while BA rose from 0.548 to 0.923 after MIX. Elsewhere BA changes ranged from $-0.05$ to $+0.07$.

MIX is fitted separately to the logits of each model, because the two models' scores are on different scales.

## S15 Chemistry pilot on development data

This pilot was decided after all transcriptomic outcomes were known. It asked, from development data alone, whether a one-shot test of the label-free repair on molecular bioactivity data was worth running.

**Data.** DrugOOD (Ji et al. 2023, cited in the main paper): ligand-based affinity prediction, core subset, IC50, with assays as domains (34,953 training compounds in 327 assays; 325 out-of-distribution validation assays). Validation and test assays

| Ref.; cohorts | Method | BA | Median BA | Gain [95% CI] | Harm % | Gate % |
|---|---|---|---|---|---|---|
| 16; 18 | Frozen | 0.723 | 0.677 | 0.000 [0.000, 0.000] | 0.0 | 0.0 |
| 16; 18 | MIX | 0.864 | 0.904 | 0.141 [0.060, 0.232] | 4.6 | 15.6 |
| 16; 18 | BG14 plug-in | 0.900 | 0.939 | 0.177 [0.084, 0.277] | 7.4 | 0.0 |
| 16; 18 | Tied + gate | 0.877 | 0.931 | 0.154 [0.068, 0.248] | 5.2 | 15.7 |
| 16; 18 | Unequal, no gate | 0.876 | 0.901 | 0.152 [0.065, 0.249] | 8.1 | 0.0 |
| 16; 18 | Unequal midpoint + gate | 0.878 | 0.929 | 0.155 [0.071, 0.248] | 3.5 | 15.6 |
| 8; 28 | Frozen | 0.715 | 0.656 | 0.000 [0.000, 0.000] | 0.0 | 0.0 |
| 8; 28 | MIX | 0.775 | 0.725 | 0.059 [0.029, 0.093] | 3.1 | 61.7 |
| 8; 28 | BG14 plug-in | 0.879 | 0.928 | 0.164 [0.095, 0.236] | 9.5 | 0.0 |
| 8; 28 | Tied + gate | 0.794 | 0.780 | 0.079 [0.042, 0.118] | 3.1 | 54.2 |
| 8; 28 | Unequal, no gate | 0.822 | 0.839 | 0.107 [0.039, 0.178] | 19.5 | 0.0 |
| 8; 28 | Unequal midpoint + gate | 0.781 | 0.739 | 0.066 [0.035, 0.100] | 2.0 | 61.7 |
| 8; matched 18 | Frozen | 0.724 | 0.688 | 0.000 [0.000, 0.000] | 0.0 | 0.0 |
| 8; matched 18 | MIX | 0.786 | 0.751 | 0.062 [0.020, 0.107] | 3.2 | 61.6 |
| 8; matched 18 | BG14 plug-in | 0.892 | 0.928 | 0.168 [0.074, 0.264] | 9.8 | 0.0 |
| 8; matched 18 | Tied + gate | 0.809 | 0.808 | 0.085 [0.033, 0.140] | 3.0 | 54.6 |
| 8; matched 18 | Unequal, no gate | 0.829 | 0.841 | 0.105 [0.011, 0.200] | 20.7 | 0.0 |
| 8; matched 18 | Unequal midpoint + gate | 0.792 | 0.763 | 0.068 [0.025, 0.116] | 2.3 | 61.6 |

Table S22: Exploratory published-method comparison. Repeat means precede equal-cohort averaging; shared 10,000-draw cohort bootstraps give pointwise gain intervals. All six methods use the same evaluation participants within each split. Reference-size panels differ in evaluation membership. Harm is a loss greater than 0.05 BA against frozen on any evaluable split; gate means deliberate retention of the frozen rule, not numerical failure. Each method has three unavailable-BA splits at size 16 and one at size 8.

| Method | SEN | SPC | $\text{Brier}_{50}$ | $\text{NLL}_{50}$ | Split SD | Threshold SD |
|---|---|---|---|---|---|---|
| Frozen | 0.670 | 0.777 | 0.253 | 1.552 | 0.015 | 0.000 |
| MIX | 0.838 | 0.890 | 0.123 | 1.187 | 0.066 | 0.424 |
| BG14 plug-in | 0.875 | 0.925 | 0.086 | 0.544 | 0.040 | 0.214 |
| Tied + gate | 0.869 | 0.885 | 0.103 | 0.595 | 0.056 | 0.309 |
| Unequal, no gate | 0.844 | 0.907 | 0.130 | 2.444 | 0.061 | 0.526 |
| Unequal midpoint + gate | 0.865 | 0.890 | – | – | 0.058 | 0.329 |

Table S23: Probability and variability summaries for the primary comparison with 16 reference participants. $\text{Brier}_{50}$ and $\text{NLL}_{50}$ (negative log-likelihood) weight both classes equally and use equal-prior component probabilities. With unequal variances, the MIX probability can exceed 0.5 outside the region its threshold classifies as cases. The midpoint ablation gives no probabilities. Split SD averages the within-cohort SDs of BA; threshold SD divides each within-cohort SD of the applied threshold by the SD of the full cohort’s scores.

share no assay and no compound with training. The official test splits were not used by any model or metric. DrugOOD is built from ChEMBL, release 30 (DOI 10.6019/CHEMBL.database.30; Zdrazil et al. 2024, cited in the main paper), which is made available under the CC BY-SA 3.0 licence.

**Models.** Morgan fingerprints (radius 2, 2,048 bits) with a class-balanced L2 logistic regression ($C$ chosen by assay-grouped cross-validation on the training split), and LightGBM with default settings as a second model.

**Rule set before the pilot.** Go to a pre-specified one-shot test only if at least five eligible validation assays had material loss and the median threshold-placement share of lost BA at those assays was at least 0.5. An assay is eligible with at least 16 compounds and at least 5 per class.

**Outcome: stop.** 74 validation assays were eligible and 36 had material loss. The median threshold-placement share at those assays was 0.19, and no assay reached 0.5. Pooled AUROC fell from 0.91 on in-distribution validation data to 0.72 on the new assays, and the median AUROC within an assay was 0.54. MIX recovered a median 0.00 of the gap at failing assays and lowered BA by more than 0.05 at 10 of the 38 other assays. Most of the lost accuracy came from overlapping scores, which no threshold can recover; the labelled diagnostic shows this, but the unlabelled scores alone do not.

# S16 Additional prior-work context

Test-time adaptation modifies predictors using unlabelled target data (Schneider et al. 2020; Wang et al. 2021); MIX leaves the ranking model fixed. Calibration can deteriorate under shift (Ovadia et al. 2019; Wald et al. 2021; Yu et al. 2022). Label-free performance estimation and shift alarms address related questions (Garg et al. 2022; Guillory et al. 2021; Baek et al. 2022;

| Cohort | $n$ | Fixed | MIX | BG14 | Tied gate | No gate | Midpoint | Harm% | Abstain% | MIX gain if omitted [95% CI] |
|---|---|---|---|---|---|---|---|---|---|---|
| GSE107361 | 37 | 0.975 | 0.968 | 0.993 | 0.993 | 0.963 | 0.996 | 12.0 | 2.0 | +0.150 [0.065, 0.243] |
| GSE109142 | 226 | 0.500 | 0.664 | 0.967 | 0.641 | 0.867 | 0.675 | 0.0 | 61.0 | +0.140 [0.054, 0.238] |
| GSE114286 | 27 | 1.000 | 0.998 | 1.000 | 1.000 | 0.996 | 1.000 | 2.0 | 3.0 | +0.149 [0.063, 0.242] |
| GSE117993 | 98 | 0.500 | 0.854 | 0.877 | 0.873 | 0.863 | 0.863 | 0.0 | 5.0 | +0.129 [0.046, 0.224] |
| GSE128682 | 30 | 0.500 | 1.000 | 1.000 | 1.000 | 1.000 | 1.000 | 0.0 | 0.0 | +0.120 [0.044, 0.205] |
| GSE14905 | 54 | 0.952 | 0.942 | 0.953 | 0.953 | 0.940 | 0.956 | 7.0 | 3.0 | +0.150 [0.064, 0.243] |
| GSE193309 | 56 | 0.981 | 0.972 | 0.942 | 0.944 | 0.972 | 0.959 | 6.0 | 1.0 | +0.150 [0.063, 0.245] |
| GSE193677 | 467 | 0.500 | 0.738 | 0.803 | 0.793 | 0.754 | 0.768 | 0.0 | 12.0 | +0.135 [0.050, 0.228] |
| GSE206171 | 61 | 0.929 | 0.876 | 0.846 | 0.869 | 0.851 | 0.889 | 32.0 | 11.0 | +0.152 [0.067, 0.246] |
| GSE232127 | 30 | 0.500 | 0.885 | 0.936 | 0.933 | 0.888 | 0.929 | 0.0 | 1.0 | +0.127 [0.046, 0.215] |
| GSE243625 | 30 | 0.500 | 0.887 | 0.934 | 0.929 | 0.891 | 0.929 | 0.0 | 1.0 | +0.127 [0.046, 0.217] |
| GSE256050 | 29 | 0.500 | 0.575 | 0.642 | 0.594 | 0.622 | 0.572 | 0.0 | 71.0 | +0.145 [0.058, 0.240] |
| GSE47908 | 54 | 0.926 | 0.920 | 0.921 | 0.922 | 0.912 | 0.922 | 6.0 | 6.0 | +0.150 [0.063, 0.242] |
| GSE66407 | 55 | 0.899 | 0.934 | 0.984 | 0.975 | 0.931 | 0.972 | 1.0 | 9.0 | +0.147 [0.059, 0.240] |
| GSE66511 | 24 | 1.000 | 1.000 | 1.000 | 1.000 | 1.000 | 1.000 | 0.0 | 0.0 | +0.149 [0.064, 0.245] |
| GSE74697 | 34 | 0.500 | 0.972 | 0.982 | 0.982 | 0.972 | 0.981 | 0.0 | 0.0 | +0.122 [0.044, 0.212] |
| GSE83687 | 77 | 0.709 | 0.741 | 0.757 | 0.758 | 0.736 | 0.760 | 3.0 | 10.0 | +0.147 [0.061, 0.242] |
| GSE97012 | 33 | 0.645 | 0.629 | 0.657 | 0.630 | 0.600 | 0.630 | 13.0 | 84.0 | +0.150 [0.064, 0.244] |

Table S24: The 18 cohorts of the primary held-out comparison (16 unlabelled reference participants; each row averages the same 100 recorded splits). Tied gate, no gate and midpoint are the BG14/MIX ablations. Harm% and Abstain% are for MIX: harm is a loss above 0.05 BA on an evaluable split, not the original non-material endpoint. The last column deletes that cohort, averages the other 17 and resamples cohorts 10,000 times (exploratory, pointwise). BG14 minus MIX ranges from $-0.031$ to $+0.303$; its positive mean survives every single-cohort deletion (0.020–0.040). Cohorts, not splits, are the units for paired uncertainty.

| Evaluation | Cohorts / people | Fixed BA | MIX BA | MIX gain [95% CI] | BG14 BA† | BG14 gain [95% CI] |
|---|---|---|---|---|---|---|
| *Linear* | | | | | | |
| Stages 1–2† | 5 / 158 | 0.726 | 0.925 | +0.199 [0.072, 0.325] | 0.906 | +0.180 [0.064, 0.296] |
| Stage 3 | 22 / 1,404 | 0.683 | 0.882 | +0.199 [0.111, 0.286] | 0.885 | +0.202 [0.119, 0.286] |
| Stage 4 | 15 / 318 | 0.827 | 0.917 | +0.090 [0.030, 0.167] | 0.914 | +0.087 [0.025, 0.166] |
| Stage 5 | 6 / 436 | 0.572 | 0.720 | +0.148 [0.049, 0.249] | 0.734 | +0.162 [0.100, 0.227] |
| *TabPFN*† | | | | | | |
| Stages 1–2 | 5 / 158 | 0.838 | 0.941 | +0.104 [−0.004, 0.247] | 0.927 | +0.089 [−0.004, 0.219] |
| Stage 3 | 22 / 1,404 | 0.797 | 0.912 | +0.116 [0.052, 0.186] | 0.905 | +0.109 [0.048, 0.178] |
| Stage 4 | 15 / 318 | 0.789 | 0.921 | +0.132 [0.060, 0.213] | 0.911 | +0.123 [0.050, 0.204] |
| Stage 5 | 6 / 436 | 0.646 | 0.705 | +0.059 [0.005, 0.117] | 0.737 | +0.091 [0.027, 0.158] |

Table S25: Exact values behind main-text Figure 2: thresholds fitted on each whole unlabelled cohort. Linear Stages 3–5 were fixed in advance; Stages 1–2 are five earlier external cohorts (E). TabPFN v2 (Hollmann et al. 2025) used the same cohorts, with material loss (fixed BA at least 0.10 below the best threshold) in 12/22 Stage-3 and 8/15 Stage-4 cohorts, and no loss exceeding 0.05 BA. †Additional analyses: Stages 1–2, all TabPFN results and BG14 except linear Stage 5, where it was pre-specified. Gain intervals use 10,000 paired cohort-bootstrap draws; the main-text Stage-3/4 Results paragraphs report hierarchical cohort/participant-bootstrap intervals. Decision rule: main-text Table 1; Stage-5 details: Section S9.

Rabanser, Günnemann, and Lipton 2019); mixture separation alone cannot certify target accuracy. Model selection under shift depends on the validation rule (Gulrajani and Lopez-Paz 2021; Koh et al. 2021).

## S17 Ethics, data and code

**Ethics and data.** All data are public, de-identified GEO and ArrayExpress series (Table S1). The analysis involved no new participants and no access to identifiers. The classifiers are retrospective research tools; no clinical use is implied.

**Code.** The code for MIX and BG14, the saved results, the frozen protocols of Stages 3–5, the scripts that draw the figures and tables, and a score-only command-line demonstration are available at https://github.com/daa46/Recov-Transcriptomic-Class-Acc.


\end{document}